\pdfoutput=1
\documentclass[11pt,a4paper]{article}
\usepackage[margin=2.5cm]{geometry}
\usepackage[T1]{fontenc}
\usepackage{lmodern}
\usepackage{microtype}
\usepackage{subcaption}
\usepackage{wrapfig}
\usepackage{array}
\usepackage[title]{appendix}
\usepackage{cite}
\usepackage{amsmath,amssymb,amsfonts}
\usepackage{amsthm}
\usepackage{algorithm}
\usepackage{algpseudocode}
\usepackage{graphicx}
\usepackage{booktabs}
\usepackage{textcomp}
\usepackage{bmpsize}
\usepackage{xcolor}
\usepackage{tikz}
\usetikzlibrary{arrows.meta,calc,decorations.pathreplacing}
\usepackage[colorlinks=true,linkcolor=blue!50!black,citecolor=blue!50!black,urlcolor=blue!50!black]{hyperref}
\def\BibTeX{{\rm B\kern-.05em{\sc i\kern-.025em b}\kern-.08em
    T\kern-.1667em\lower.7ex\hbox{E}\kern-.125emX}}
\graphicspath{{images/}}

\newfloat{game}{tbp}{lgm}
\floatname{game}{Game}

\theoremstyle{definition}
\newtheorem{definition}{Definition}
\newtheorem{lemma}{Lemma}
\newtheorem{proposition}{Proposition}
\newtheorem{assumption}{Assumption}

\newcommand{\spn}{\operatorname{span}}
\newcommand{\Mp}{M}
\newcommand{\Mf}{M_F}
\newcommand{\Ak}{A_k^{(i)}}
\newcommand{\hAk}{\hat A_k^{(i)}}

\newcommand{\LEARN}{\textup{\textsc{Learn}}}
\newcommand{\INFER}{\textup{\textsc{Infer}}}
\newcommand{\GENDATA}{\textup{\textsc{GenData}}}

\newcommand{\source}{\mathsf{src}}
\newcommand{\corpus}{\mathsf{data}}

\newcommand{\Adv}{\mathcal{A}}
\newcommand{\norm}[1]{\left\|#1\right\|}

\newcommand{\bpos}{\ell}%
\newcommand{\hdet}{h_{\mathrm{det}}}
\newcommand{\hround}{h_{\mathrm{round}}}
\newcommand{\hreg}{h_{\mathrm{reg}}}

\newcommand{\epsnn}{\xi}
\newcommand{\Wh}{\mathcal{H}}

\begin{document}

\title{Cryptanalytic Extraction of Deeper Quantized Neural Networks Beyond \texttt{float64}}

\author{Mathis Ayma \quad Damian Viz\'{a}r \quad Giulio Masinelli\\
CSEM, Neuch\^{a}tel, Switzerland}
\date{}

\maketitle

\begin{abstract}
Cryptanalytic model extraction recovers the parameters of a neural network, up to its symmetries, from black-box queries alone. Since the paper of Carlini, Jagielski and Mironov at CRYPTO 2020, a line of work has made these attacks faster and able to reach deeper networks. This progress raises a practical question: can they be applied to models that are actually deployed? Two limitations stand in the way. The attacks have only been demonstrated on small networks, and end-to-end black-box extraction assumes a target evaluated in high precision, typically 64-bit floating point. The first limitation still leaves real targets: small networks with quantized weights are exactly what runs on Edge devices. The second limitation has so far kept these targets out of reach of such attacks, because models on the Edge compute their activations in lower precision: either 32-bit floating point (\texttt{float32}), or 16-bit integers (\texttt{int16}). It is tempting to hope that this low precision, adopted for efficiency, also protects the model. We show that it does not. We present, to our knowledge, the first end-to-end cryptanalytic extraction of fully connected ReLU networks with weights quantized to 4 or 8 bits under \texttt{float32} activations, and to 4 bits under \texttt{int16} activations. For example, we extract a 256-64-64-64-1 network with 8-bit weights and \texttt{float32} activations, and a 128-64-64-16-1 network with 4-bit weights and \texttt{int16} activations. Weight quantization also lets an offline search recover weights that previous attacks cannot reach, and giving up a known part of the input space extends the extraction to 8 hidden layers.
\end{abstract}

\section{Introduction}
\label{sec:intro}
A model that answers queries leaks information about itself. The simplest
attacks use these answers to train a surrogate~\cite{tramer2016stealing}, which
imitates the target without reproducing its parameters. Cryptanalytic
extraction is more ambitious: it recovers the parameters themselves, borrowing ideas
from differential cryptanalysis~\cite{biham1991}. A ReLU network is
piecewise affine, so each neuron leaves a fold in the output, and by locating these folds and estimating their orientations with well-chosen queries, Carlini et al.~\cite{carlini2020}
recovered the weights layer by layer. The attack has since become
faster~\cite{canales2024,foerster2024}, and it now covers deeper
networks~\cite{navigating-deep}, hard
labels~\cite{chen2024hardlabel,carlini2024polynomialtimecryptanalyticextraction,ito2026hardlabel},
other activation functions~\cite{qi2026activations,asselineau2026nonlinear} and
convolutional networks~\cite{sun2026cnn,liu2026maxpool}.
Despite this progress, one question remains open: can the attack be applied to
models that are actually deployed? Two limitations stand in the way. It has
only succeeded on small networks, and it needs all inputs, outputs and computation in
\texttt{float64}.

The first limitation is less of a limitation than it may seem. The capabilities of cryptanalytic model extraction have remained limited to small and shallow ReLU networks, far
from the large models served in the cloud. But machine learning is no longer confined to the data center. To save latency, bandwidth and energy, more and more models run
directly on the device: an IoT sensor, a microcontroller, an Edge-AI
accelerator. These models are small by necessity, which makes them plausible targets for the attack.
They are also exposed, and worth stealing. A network that used to sit behind a
cloud service is now shipped in thousands of copies, and each copy ends up in
the hands of whoever buys the device. The manufacturer can protect the memory,
so that the weights cannot be read out, but the device must still answer
queries. Copying the weights means copying the model,
with all the data, engineering effort and compute that went into it. And the
damage goes beyond intellectual property: these models are increasingly used in
security-critical applications, such as intrusion detection or biometric
authentication, where an adversary who knows the weights can search for the
inputs that evade them~\cite{ayub2020evasion}.

The second limitation is the real obstacle, because it rules out these targets
too. All the attacks above assume an exact \texttt{float64} oracle
(Table~\ref{tab:prior-settings}), which they probe with arbitrarily small
steps. A microcontroller offers nothing of the kind. Its weights are stored quantized on
a few bits and its activations are computed in \texttt{float32} or in small
integers, so every answer comes with a rounding error, and Xu et
al.~\cite{xu2026finiteprecision} showed that this error makes the attack
harder. This tempts the defender to hope that quantization, adopted to
save memory, can perhaps also protect the model, for free.

\begin{table}[!t]
\centering
\footnotesize
\caption{Settings of the successful cryptanalytic extractions.}
\label{tab:prior-settings}
\begin{tabular}{p{4.3cm}p{3cm}lll}
\toprule
Work & Focus & Oracle precision & Weights & Output \\
\midrule
Carlini et al.~\cite{carlini2020}, Canales-Mart{\'i}nez et al.~\cite{canales2024}, Foerster et al.~\cite{foerster2024} & ReLU networks, sign recovery & \texttt{float64} & real-valued & soft \\
Chen et al.~\cite{chen2024hardlabel}, Carlini et al.~\cite{carlini2024polynomialtimecryptanalyticextraction}, Ito et al.~\cite{ito2026hardlabel} & hard label & \texttt{float64} & real-valued & hard \\
Liu et al.~\cite{navigating-deep} & deep networks & \texttt{float64} & real-valued & soft \\
Qi et al.~\cite{qi2026activations}, Asselineau et al.~\cite{asselineau2026nonlinear} & other activations & \texttt{float64} & real-valued & soft, hard \\
Sun et al.~\cite{sun2026cnn}, Liu et al.~\cite{liu2026maxpool} & CNNs, avg. and max pooling & \texttt{float64} & real-valued & soft, hard \\
\midrule
Ours & per-tensor quantized DNNs & \texttt{float32} or \texttt{int16} & 4- or 8-bit lattice & soft \\
\bottomrule
\end{tabular}
\end{table}

This paper lifts the second limitation for \texttt{float32} and
\texttt{int16} activations, and shows that in these two modes the hope is
unfounded. Cryptanalytic extraction survives the loss of precision, and
weight quantization, far from being an obstacle, helps prevent the errors
from accumulating. The reason is simple. A quantized weight can only take a
few values, on a known grid. Our technique therefore moves from
\emph{estimating} weights that live in arbitrarily precise reals to
\emph{decoding} weights that live in a small, finite lattice: instead of
approximating each weight from noisy measurements, the adversary only has to
decide which point of the lattice is the right one, and the right decision
contains no error at all. Our contributions are the following.

\begin{itemize}
\item \textbf{Extraction under finite precision.} We give, to our knowledge,
the first cryptanalytic extraction of networks computed in \texttt{float32} or
\texttt{int16}. At this precision, critical points cannot be located. To
recover the weights, our attack does not need them: it only detects that a
boundary lies between two queries, and compares the slopes on both sides. The
step size between queries must be large enough for the signal to exceed the
noise, and small enough for the queries to stay in one linear region. The step
sizes that satisfy both form a \emph{window of attackability}, which a cheap
experiment on the first layer finds.
\item \textbf{Quantization as a tool for the adversary.} Since quantized weights
lie on a lattice, we recover them exactly. This lattice structure enables an offline search for the
weights that prior cryptanalytic attacks cannot recover, which pushes back the
depth limit of the original attack~\cite{carlini2020}.
\item \textbf{Trading coverage for depth.} Some weights remain out of
reach of any boundary-based attack~\cite{navigating-deep}. Rather than guessing
them, we give up the input regions that they govern. The attack then reaches 8
hidden layers, yielding functional equivalence on a smaller input space region, known to the adversary.
\end{itemize}

\section{Preliminaries and Notation}
\label{sec:prelim}
\label{sec:threat-model}
We first fix the notation (mostly following previous works~\cite{carlini2020,navigating-deep}), and then recall the principle of
cryptanalytic extraction.

A network with $L$ hidden layers and architecture
$d_0\text{-}d_1\text{-}\cdots\text{-}d_{L+1}$ maps an input of dimension $d_0$
to a scalar output ($d_{L+1} = 1$). Its parameters are
$\theta = (A^{(i)}, b^{(i)})_{1 \le i \le L+1}$, with weight matrices
$A^{(i)} \in \mathbb{R}^{d_i \times d_{i-1}}$ and bias vectors
$b^{(i)} \in \mathbb{R}^{d_i}$. Starting from $\phi^{(0)}(x) = x$, each layer $i$
computes its \emph{preactivation} and its \emph{activation},
\[
  z^{(i)}(x) = A^{(i)} \phi^{(i-1)}(x) + b^{(i)},
  \qquad
  \phi^{(i)}(x) = \sigma\bigl(z^{(i)}(x)\bigr),
\]
and the output is the last preactivation, $f_\theta = z^{(L+1)}$. The function
$\sigma$ is applied componentwise, with $\textrm{ReLU}(\cdot)=\max(\cdot,0)$, in the
\texttt{float32} setting, and $\mathrm{ReLU6}(\cdot) = \min(\max(\cdot,0),6)$ in the
\texttt{int16} setting (Section~\ref{sec:setting}).

The neuron $\eta_k^{(i)}$ is the $k$-th unit of layer $i$. It has a weight row
$A_k^{(i)}$, which we write as a column vector of $\mathbb{R}^{d_{i-1}}$, a
bias $b_k^{(i)}$ and a preactivation $z_k^{(i)}(x)$. Its \emph{boundary} is the
set of inputs where this preactivation reaches a kink of $\sigma$, that is
$0$, and also $6$ for ReLU6. A point of this boundary is a \emph{critical
point} of the neuron.

Between these boundaries, the network is affine. The \emph{activation
pattern} of an input $x$ records, for each neuron, whether it is on the linear
part of $\sigma$, that is, not saturated. For layer $i$, it is represented by the diagonal
$0/1$ matrix $I^{(i)}(x)$, whose $k$-th entry is $1$ when $\eta_k^{(i)}$ is on
this linear part. The neuron is then said to be \emph{active}, or \emph{on}, at
$x$, and \emph{inactive}, or \emph{off}, otherwise. The inputs that share the
same pattern constitute a \emph{linear region}, on which $f_\theta$ is affine.

Inside the \emph{linear region} where $x$ lies, two quantities connect the neuron $\eta_k^{(i)}$ to
the input and to the output of the network. On the input side, the
\emph{propagation matrix}
\[
  P_x^{(i-1)} = I^{(i-1)}(x)\,A^{(i-1)} \cdots I^{(1)}(x)\,A^{(1)}
  \;\in\; \mathbb{R}^{d_{i-1} \times d_0}
\]
carries an input displacement $\Delta$ to the input of layer $i$: as long as
$x + \Delta$ stays in the region of $x$,
\[
  \phi^{(i-1)}(x + \Delta) - \phi^{(i-1)}(x) = P_x^{(i-1)} \Delta .
\]
For the first layer, $P_x^{(0)}$ is the identity. On the output side, the
\emph{downstream gain}
\[
  c_k^{(i)} = \bigl[A^{(L+1)} I^{(L)}(x)A^{(L)} \cdots
  I^{(i+1)}(x)A^{(i+1)}\bigr]_k
\]
is the factor by which a change in the activation of $\eta_k^{(i)}$ reaches the
output. Both depend on $x$ only through its activation pattern.

Cryptanalytic extraction~\cite{carlini2020} exploits this piecewise affine
structure. We recall the original attack, which assumes an exact oracle,
$\mathcal{O}(x) = f_\theta(x)$.

A ReLU network is a piecewise affine function. As long as no neuron
switches between the two regimes of $\sigma$, the network is a plain affine
map of its input. When the input crosses the boundary of a neuron
$\eta_k^{(i)}$, the output stays continuous but abruptly changes slope,
like a fold in a sheet of paper. Each neuron leaves one such fold in the
input space, and the position and orientation of that fold are dictated by
its weight row $A_k^{(i)}$ and bias $b_k^{(i)}$. The attack recovers the
network by finding these folds and measuring them.

The adversary first moves along a line in the input space and tests whether
the output is still affine with the second difference
\[
  D(x;h,v) = \mathcal{O}(x+hv) - 2\,\mathcal{O}(x) + \mathcal{O}(x-hv),
\]
which is zero inside a linear region and nonzero across a fold. A binary
search then locates a critical point $x^\circ$ lying exactly on the boundary of
$\eta_k^{(i)}$. At $x^\circ$, and for a step $h$ small enough to cross no other
boundary, the contributions of all other neurons cancel in the second
difference, and only the kink of the switching neuron remains:
\[
  \bigl|D(x^\circ;h,v)\bigr| = h\,\bigl|\kappa(v)\bigr|,
  \qquad
  \kappa(v) = c_k^{(i)} A_k^{(i)\top} P_{x^\circ}^{(i-1)} v .
\]
The measurement is thus proportional to how strongly the direction $v$
excites the neuron: the propagation matrix $P_{x^\circ}^{(i-1)}$ carries $v$ to
the input of the neuron, the weight row $A_k^{(i)}$ turns it into a change
of preactivation, and the downstream gain $c_k^{(i)}$ carries that change
to the output. Since $P_{x^\circ}^{(i-1)}$ is known from the layers already
extracted, repeating the measurement along several directions $v$ gives a
linear system whose solution is $c_k^{(i)} A_k^{(i)}$, the weight row up to a
scalar; we call any scalar multiple of it the \emph{signature} of the neuron. The magnitude of this scalar does not matter,
since rescaling a neuron can be undone in the next layer without changing
$f_\theta$; its sign is recovered in a separate step
(Section~\ref{sec:sign-recovery}). The bias follows from the fact that the
preactivation vanishes at $x^\circ$ (Section~\ref{sec:bias}).

Doing this for every neuron recovers the first layer, and the adversary then
proceeds layer by layer. The whole procedure relies on two freedoms: steps
$h$ that can be made arbitrarily small, and outputs that are observed
exactly. These are precisely the two freedoms that a finite-precision
oracle removes (Section~\ref{sec:precision}).

\section{Threat Model and Security Definitions}
\label{sec:game}
This section states what we attack, what the adversary is given, and when an
extraction counts as a success.

\subsection{Target and adversary}
\label{sec:setting}

\begin{wraptable}{r}{0.45\linewidth}
\centering
\footnotesize
\caption{Configurations of our attack}
\label{tab:configs}
\begin{tabular}{llll}
\toprule
Setting & Activation & Weights & Output \\
\midrule
\texttt{float32} & ReLU  & 4 or 8 bits & soft \\
\texttt{int16}   & ReLU6 & 4 bits & soft \\
\bottomrule
\end{tabular}
\end{wraptable}
We target fully connected networks $f_\theta : \mathcal{X} \to \mathbb{R}$
(Section~\ref{sec:prelim}). We consider the two
configurations of Table~\ref{tab:configs}, which we call the \texttt{float32}
and the \texttt{int16} settings, after the precision in which the activations
are computed. The weights are quantized on 4 or 8 bits in the \texttt{float32}
setting, and on 4 bits in the \texttt{int16} setting. In both, they are
quantized \emph{per tensor}: all the weights of a layer share a single
quantization scale. The model returns \emph{soft outputs}: the value
$f_\theta(x)$ itself, up to the rounding error of the device, as opposed to
\emph{hard labels}, where only a label derived from it, for instance its sign,
is returned.

\label{sec:adversary}
The adversary $\Adv$ has neither prior knowledge nor direct leakage of the parameters $\theta$. Its only access
to the target is the inference oracle $\mathcal{O}(x) = \INFER(x,f_\theta) = f_\theta(x) + e(x)$,
where $e(x)$ is the rounding error of the device (Section~\ref{sec:noise}).
In addition to the oracle, $\Adv$ receives two public inputs.
\begin{itemize}
  \item \textbf{Architecture.} The number of layers and their widths, denoted
        $\mathsf{arch}$.
  \item \textbf{Quantization.} The bit-width $b_w$ of the weights, but not the
        quantization scales.
\end{itemize}
In practice, the architecture assumption has been removed for
\texttt{float64} oracles~\cite{rolnick2020reverse,shen2026unknownarch}, and
side channels recover the architecture on
microcontrollers~\cite{batina2019csinn}. Side channels also reveal the
quantization bit-width on dataflow accelerators~\cite{lomet2025sidechannel}. These two inputs are not capabilities of the
adversary but a description of the target. Together with the source $\source$
of the training data, they form the \emph{model specification}
\[
  \mathsf{Mod} = (\mathsf{arch},\, b_w,\, \source),
\]
which parameterizes Game~\ref{alg:extgame}. The rest of the target, the
setting of Table~\ref{tab:configs} (activation, per-tensor quantization and
soft outputs), is fixed: it defines the class of models we attack.

\paragraph{Remark.}
The number of queries is a property of the adversary, not of the game: the
oracle answers every query and the game does not count them. We say that
$\Adv$ is an \emph{$N$-query adversary} if it issues at most $N$ queries, and
state our results for any such adversary. Since an Edge device is in $\Adv$'s
hands, $N$ is limited only by inference latency.

\subsection{Goals and success measures}
\label{sec:funceq}
\label{sec:two-adversaries}
Our attacks output a surrogate $f_{\hat\theta}$. This surrogate may serve two different real-world objectives, each with distinct requirements.
\begin{itemize}
  \item \textbf{Model stealing.} The adversary wants the model itself, as
        a valuable asset: a faithful copy saves the data, engineering and
        compute needed to produce it, and can be redeployed or resold. The
        surrogate must then agree with the target on (nearly) the whole input space.
  \item \textbf{Evasion.} The adversary wants a white-box model on which to
        craft evasion attacks that are guaranteed to carry over to the deployed target. It starts from a
        clean input $x_0$ and searches the surrogate, within the ball of
        radius $\varepsilon$ around $x_0$, for an input $x'$ whose response
        differs. The attack succeeds if the response of the target differs at
        $x'$ as well. The surrogate only needs functional equivalence where the attack can
        land, i.e., on most of the ball around the inputs that the
        adversary chooses to attack.
\end{itemize}
We define one score for each goal.
For model stealing, success is measured by how closely the surrogate
reproduces the target over the whole input space.
\begin{definition}[Functional-equivalence score]
\label{def:funceq-score}
Let $\mu$ be the uniform distribution over $\mathcal{X}$, and
$\mathrm{tol} \ge 0$ a tolerance. The \emph{functional-equivalence score} is
the fraction of inputs on which the two responses agree within $\mathrm{tol}$,
\[
  \mathtt{FuncEq}_{\mathrm{tol}}(f_{\hat\theta},f_\theta)
  = \Pr_{x\sim\mu}\!\bigl[\,
    \norm{f_{\hat\theta}(x) - f_\theta(x)}_\infty \le \mathrm{tol}
  \,\bigr].
\]
\end{definition}
A score of $1$ means that the surrogate is functionally equivalent to the
target up to $\mathrm{tol}$. The score also accounts for partial and failed
extractions: a surrogate that is exact only on part of the input space, for
instance because a region has been given up (Section~\ref{sec:unreachable}),
scores the fraction that it covers, and a failed extraction scores close to
$0$. In our experiments, we estimate the score by Monte-Carlo sampling of~$x$.

A global score does not say how the surrogate behaves \emph{around} an input,
which is what evasion relies on. We therefore define a local version, which
counts an input only if the two models agree on most of a ball around it.
\begin{definition}[Local functional equivalence]
\label{def:local-funceq}
Let $\mathrm{tol} \ge 0$ be a tolerance, $\varepsilon \ge 0$ a radius and
$\gamma \in (0,1]$ a density. An input $x \in \mathcal{X}$ is
\emph{$(\mathrm{tol},\varepsilon,\gamma)$-covered} by the surrogate if the two
responses agree within $\mathrm{tol}$ on a fraction at least $\gamma$ of the
ball around it,
\[
  \Pr_{x'\sim\mathcal{U}(\mathcal{B}_\infty(x,\varepsilon)\cap\mathcal{X})}
  \bigl[\,\norm{f_{\hat\theta}(x') - f_\theta(x')}_\infty \le \mathrm{tol}\,\bigr]
  \;\ge\; \gamma.
\]
The \emph{local functional-equivalence score} is the fraction of inputs that
are covered,
\[
  \mathtt{LocFuncEq}_{\mathrm{tol},\varepsilon,\gamma}(f_{\hat\theta},f_\theta)
  = \Pr_{x\sim\mu}\bigl[\,x \text{ is } (\mathrm{tol},\varepsilon,\gamma)
    \text{-covered}\,\bigr].
\]
\end{definition}
The radius $\varepsilon$ sets how local the score is, and the density $\gamma$
how demanding. For $\varepsilon = 0$ the ball is the input itself, so
$\mathtt{LocFuncEq}_{\mathrm{tol},0,\gamma} = \mathtt{FuncEq}_{\mathrm{tol}}$:
the local score generalizes the global one. Around a covered input, the
surrogate and the target disagree by more than $\mathrm{tol}$ on at most a
fraction $1-\gamma$ of the ball.

\begin{game}[H]
\caption{$\textsc{ModelExtGame}_{\Adv}(\mathsf{Mod},\beta,\varepsilon,\gamma,\mathrm{tol})$}
\label{alg:extgame}
\begin{algorithmic}[1]
\State $(\mathsf{arch}, b_w, \source) \leftarrow \mathsf{Mod}$
\State $\corpus \leftarrow \GENDATA(\source)$ \Comment{training-data generation}
\State $f_\theta \leftarrow \LEARN(\varnothing,\corpus,\mathsf{arch},b_w)$ \Comment{target training}
\State $\mathcal{O} \leftarrow \INFER(\,\cdot\,,f_\theta)$ \Comment{inference oracle}
\State $f_{\hat\theta} \leftarrow \Adv^{\mathcal{O}}(\mathsf{arch}, b_w)$
  \Comment{outputs surrogate}
\If{$\mathtt{LocFuncEq}_{\mathrm{tol},\varepsilon,\gamma}(f_{\hat\theta},f_\theta) \geq \beta$}
  \State \Return $1$ \Comment{adversary wins}
\Else
  \State \Return $0$
\EndIf
\end{algorithmic}
\end{game}
The target is trained from scratch, with architecture $\mathsf{arch}$ and
weight bit-width $b_w$, on data generated from the source $\source$.
The adversary is given $\mathsf{arch}$ and $b_w$ (it has no access to the
source $\source$, nor to the training data $\corpus$), queries the resulting
oracle and outputs a surrogate. It wins if the surrogate covers a fraction at least
$\beta$ of the input space. The winning condition does not depend on the
number of queries; the query budget only enters through the class of
adversaries over which the advantage is bounded.

\begin{definition}[Extraction advantage]
\label{def:advantage}
The \emph{advantage} of an adversary $\Adv$ is
\[
  \begin{split}
  \mathrm{Adv}_{\Adv}&(\mathsf{Mod},\beta,\varepsilon,\gamma,\mathrm{tol}) \\
  &= \Pr\bigl[\,\textsc{ModelExtGame}_{\Adv}(\mathsf{Mod},\beta,
    \varepsilon,\gamma,\mathrm{tol}) = 1\bigr],
  \end{split}
\]
where the probability is over the training data, the training of the target
and the randomness of $\Adv$. We say that $\Adv$ is an \emph{$N$-query adversary} if it issues at most $N$
queries, and we report the number of queries used by each of our attacks.
\end{definition}

The two goals of Section~\ref{sec:two-adversaries} are two choices of
parameters in this game (Table~\ref{tab:goals}).

\begin{table}[!t]
\centering
\footnotesize
\caption{Real-world attacks as parameters of Definition~\ref{def:advantage}}
\label{tab:goals}
\begin{tabular}{llll}
\toprule
Goal & $\varepsilon$ & $\gamma$ & $\beta$ \\
\midrule
Model stealing & $0$ & any & close to $1$ \\
Evasion & perturbation budget & close to $1$ & can be small \\
\bottomrule
\end{tabular}
\end{table}

\subsection{Experimental setup}
\label{sec:setup}
In our experiments, the procedures of Game~\ref{alg:extgame} are
instantiated as follows.

\medskip
\noindent
$\GENDATA(\source)$: The source $\source$ we use in the experiments is the
        \texttt{make\_classification} generator of scikit-learn, with two
        classes and two Gaussian clusters per class. It returns a dataset $\corpus$ of $200\,d_0$ samples.
        Each feature is scaled to $[-10,10]$, so the input space is the box
        $\mathcal{X} = [-10,10]^{d_0}$.

\smallskip
\noindent
$\LEARN(\varnothing,\corpus,\mathsf{arch},b_w)$: The network is trained from scratch
        to minimize the mean squared error between its output and the class
        label ($0$ or $1$), with SGD with momentum (learning rate $0.005$,
        momentum $0.9$, batch
        size $64$, $600$ epochs). It is retrained with another seed until its
        training accuracy is at least $0.8$ and every hidden neuron has a
        boundary inside $\mathcal{X}$, that is, it is on for some inputs of
        $\mathcal{X}$ and off for others. A neuron without such a boundary is
        always off or always on, and our attack cannot extract it
        (Section~\ref{app:out-of-scope}).
        Its weights are then quantized, layer by layer, on $b_w$ bits with a
        standard symmetric per-tensor quantizer: all the weights of a layer
        share one quantization scale, set by the largest absolute
        weight, and a zero point of zero. The biases are not quantized and remain
        \texttt{float32} values. In the \texttt{float32} setting, the
        activation is the ReLU. In the \texttt{int16} setting, the network
        is trained with BatchNorm and ReLU6, and each BatchNorm layer is
        merged into the preceding linear layer before quantization.

\smallskip
\noindent
$\INFER(x,f_\theta)$: Oracle inputs and  outputs are \texttt{float32}
        values. In the \texttt{float32} setting, all computations are in
        \texttt{float32}. In the \texttt{int16} setting, the activations are
        also quantized on 16 bits: the output of each ReLU6 is rounded to
        one of $2^{16}$ levels over $[0,6]$. We simulate this quantization
        in \texttt{float32}.

\section{Extraction Under Finite Precision}
\label{sec:precision}
The previous section fixed what the adversary must achieve. We now show how
to achieve it, starting with the first obstacle: the finite precision of the
oracle. Cryptanalytic extraction~\cite{carlini2020} was developed for oracles
evaluated in \texttt{float64}. Deployed models compute their activations in
\texttt{float32} or in small integers, so every answer carries a rounding
error.

\newcommand{\Step}{\State $\bullet$\ }
\begin{algorithm}[t]
\caption{Attack overview}
\label{alg:pipeline}
\begin{algorithmic}
\Require oracle $\mathcal{O}$, noise bound $\epsnn$, step $h$
  \Comment{\S\ref{sec:window}}
\For{each hidden layer $i = 1, \dots, L$}
  \While{a neuron of layer $i$ is unsolved}
    \Step find a boundary of a neuron
      \Comment{\S\ref{sec:problem1}}
    \Step measure the slope change across it
      \Comment{\S\ref{sec:problem1}}
    \Step stack the equations of its neuron
    \Step solve them for its weight row
      \Comment{\S\ref{sec:integer-frame}, \S\ref{sec:problem2}}
  \EndWhile
  \Step recover the bias of each neuron
    \Comment{\S\ref{sec:bias}}
  \Step recover the sign of each neuron
    \Comment{\S\ref{sec:sign-recovery}}
\EndFor
\Step fit the last layer by least squares
\State \Return $\hat\theta$
\end{algorithmic}
\end{algorithm}

Algorithm~\ref{alg:pipeline} gives an overview of our attack. It follows the
attack of Carlini et al.~\cite{carlini2020}: the network is extracted layer by
layer, and each neuron is recovered from the change of slope that it causes in
the output. The comments give the sections where we change a step so that it
works with a noisy oracle. All the steps rely on one tool, the \emph{second
difference} (Section~\ref{sec:noise}), and share one parameter, the step $h$.

\subsection{Noise and the second difference}
\label{sec:noise}

Following Xu et al.~\cite{xu2026finiteprecision}, the oracle is the target plus
a rounding error, $\mathcal{O}(x) = f_\theta(x) + e(x)$. Their bound on $e(x)$
depends on the input. For practicality, we use a single bound $\epsnn$
instead. The adversary
obtains it before the attack, by estimating the 99th percentile of $|e(x)|$
from black-box queries alone, without knowledge of the target parameters
(Appendix~\ref{app:noise-estimation}). For the analysis, we then treat $\epsnn$
as an upper bound, $|e(x)| \le \epsnn$. The few errors that exceed it only
produce wrong equations, which the validation of Section~\ref{sec:row-validation}
rejects: they cost queries, not correctness.

Our central primitive is the \emph{second difference}. For a base point $x$,
a unit direction $v$ and a step $h$,
\begin{equation}
\begin{split}
  D(x;h,v) &:= \mathcal{O}(x+hv) - 2\,\mathcal{O}(x)
              + \mathcal{O}(x-hv) \\
  &\phantom{:}= S + E ,
\end{split}
  \label{eq:second-diff}
\end{equation}
where the \emph{signal} $S$ and the \emph{noise} $E$ are the same expression
evaluated on $f_\theta$ and on $e$; we write $D$ when $x$, $h$ and $v$ are
clear. Each of the three queries errs by at most $\epsnn$, so $|E| \le
4\epsnn$. The signal depends on the boundaries that the segment
$[x-hv,\,x+hv]$ crosses:
\begin{itemize}
  \item if it crosses none, $f_\theta$ is affine on it and $S = 0$;
  \item if it crosses exactly one, of the neuron $\eta^{(i)}_k$, at
        $x + \bpos h v$ with $|\bpos| < 1$, only the kink remains: the output
        changes slope by the \emph{unit response}
        $\kappa(v) = c^{(i)}_k A^{(i)\top}_k P^{(i-1)}_x v$
        (Lemma~\ref{lem:jump} below) over a length $h(1-|\bpos|)$, so
        $|S| = |\kappa(v)|\,h\,(1-|\bpos|)$.
\end{itemize}

The adversary declares a boundary when $|D| > 4\epsnn$. Without a boundary,
$|D| = |E| \le 4\epsnn$, so the test never raises a false alarm. With one,
$|D| \ge |S| - 4\epsnn$, so the boundary is always detected once
$|S| > 8\epsnn$. The reliability of the test is thus measured by the
\emph{signal-to-noise ratio} of a centered boundary,
\begin{equation}
  \mathrm{SNR} = \frac{h\,|\kappa(v)|}{4\epsnn},
  \label{eq:snr}
\end{equation}
and detection is guaranteed when $\mathrm{SNR}\,(1-|\bpos|) > 2$. The noise is
fixed by the oracle, but the signal grows with the step. We call the smallest
step that detects a centered boundary the \emph{detection step},
$\hdet = 8\epsnn/|\kappa(v)|$. Against the noise, a larger step always helps;
what limits it is the geometry of the boundaries, as we see next.

\subsection{Detecting boundaries, certifying probes}
\label{sec:problem1}
In their original attack, Carlini et al.~\cite{carlini2020} locate a critical
point (Section~\ref{sec:prelim}) by a binary search along a line. This fails here for
two reasons: at low precision the oracle error swamps the
search~\cite{xu2026finiteprecision}, and with quantized inputs a critical
point is almost never a valid input, so it can be neither queried nor
pinpointed. We therefore keep only what the second difference provides,
\emph{detection}: at a step $h \ge \hdet$, it tells whether a boundary lies
between $x-hv$ and $x+hv$. It returns two neighboring linear regions rather than a
point. From them, we want to extract linear equations involving the weights,
and these equations cannot refer to the position of the boundary. The
difference of the linear maps of the two linear regions provides such equations.

\begin{lemma}[Jacobian jump across a neuron boundary]
\label{lem:jump}
Let $x^+$ and $x^-$ lie in two neighboring linear regions whose common facet lies
on the boundary of neuron $\eta^{(i)}_k$, so that moving from one to the other
toggles this neuron and no other, the neuron being active at $x^+$. Let
$J_{x^+}$ and $J_{x^-}$ be the linear maps of $f_\theta$ on the two linear regions.
Then
\[
  J_{x^+} - J_{x^-} = c_k^{(i)}\, A_k^{(i)\top} P_{x^+}^{(i-1)} ,
\]
where the propagation matrix $P_{x^+}^{(i-1)}$ and the downstream gain
$c_k^{(i)}$ (Section~\ref{sec:prelim}) are common to the two linear regions.
\end{lemma}

\begin{proof}
By the chain rule, $J_x = A^{(L+1)} I^{(L)}(x) A^{(L)} \cdots I^{(1)}(x)
A^{(1)}$. The two linear regions differ only by the $k$-th diagonal entry of
$I^{(i)}$, which is $1$ at $x^+$ and $0$ at $x^-$.
\end{proof}
Instead of a derivative centered on the boundary~\cite{carlini2020}, we measure
each linear map inside its own linear region, and subtract. With one base point per linear region and a common displacement
$\Delta = hv$,
four queries give the \emph{discrete relation}
\begin{equation}
  \begin{split}
  y(\Delta) &:= \bigl[f_\theta(x^++\Delta) - f_\theta(x^+)\bigr] \\
             &\phantom{:}\quad - \bigl[f_\theta(x^-+\Delta) - f_\theta(x^-)\bigr] \\
  &\phantom{:}= c_k^{(i)}\, A_k^{(i)\top} \bigl(P_{x^+}^{(i-1)}\Delta\bigr).
  \end{split}
  \label{eq:discrete-relation}
\end{equation}
It carries the same information as the relation of Carlini
et al.~\cite{carlini2020}, with no evaluation at a boundary and no step going
to zero. With the oracle $\mathcal{O}$, it holds up to an error of at most
$4\epsnn$.

\begin{figure}[!t]
  \centering
  \includegraphics[width=0.5\linewidth]{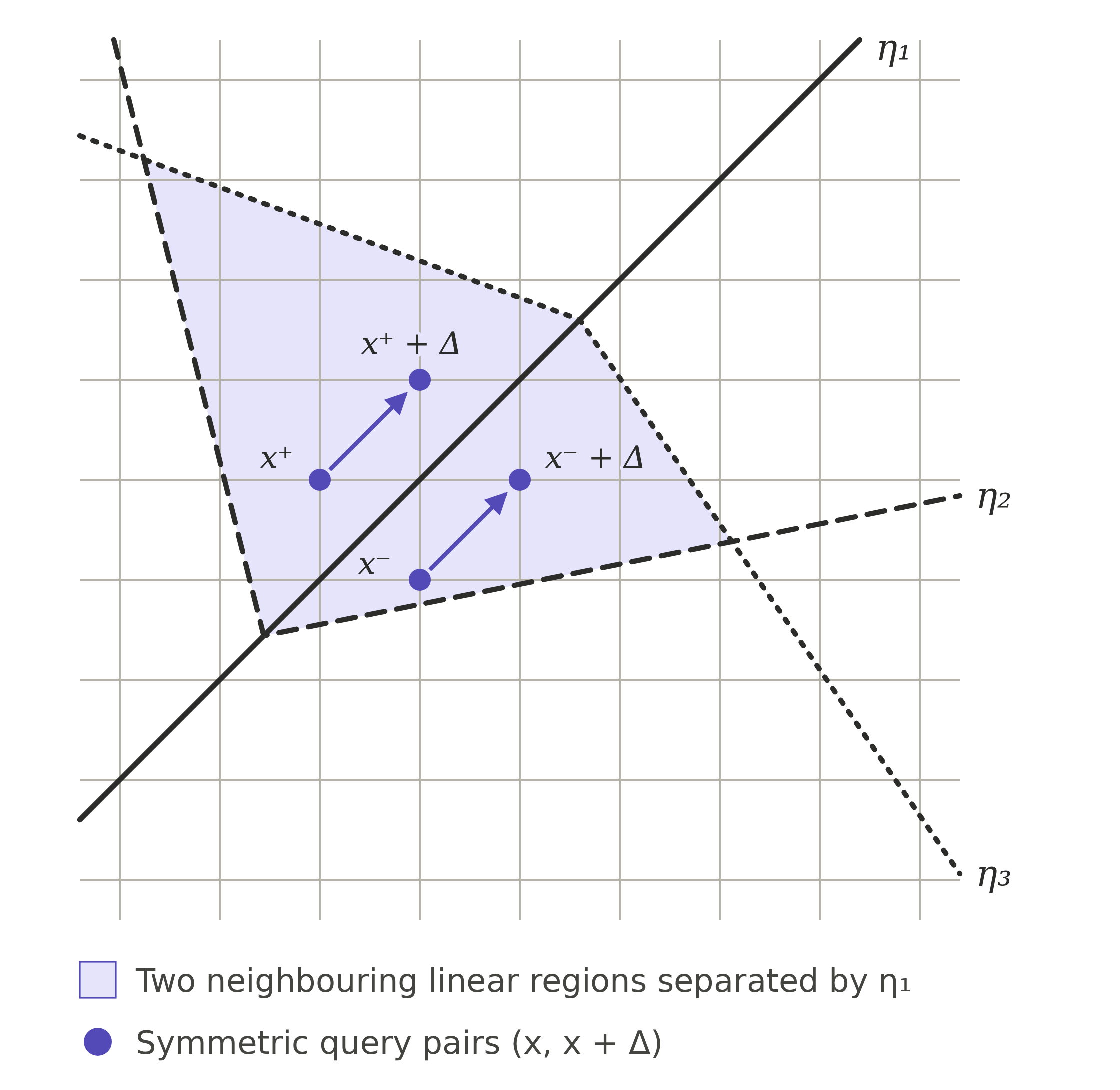}
  \caption{The discrete relation. $x^+$ and $x^-$ are grid points in two linear regions
  separated by the boundary $\eta_1$; $\eta_2$ and $\eta_3$ (dashed) are not
  crossed. Probing both with the same displacement $\Delta$ gives four
  queries, from which Lemma~\ref{lem:jump} recovers the Jacobian jump, without
  ever representing the boundary.}
  \label{fig:discrete-relation}
\end{figure}

\label{sec:problem3}
Relation~\eqref{eq:discrete-relation} holds only if each \emph{probe}, the
segment from a base point to its displaced point, stays in its own linear
region: $x^+ + \Delta$ in the region of $x^+$, and $x^- + \Delta$ in that of
$x^-$. A longer displacement may cross a further boundary, such as $\eta_2$ or
$\eta_3$ in Fig.~\ref{fig:discrete-relation}, and $y(\Delta)$ is then no longer
the Jacobian jump~\cite{xu2026finiteprecision}. This bounds the step from
above. We call the largest step for which both probes stay in their regions
the \emph{regularity step} $\hreg$. It depends on the base points and on the
direction, and since linear regions are convex, every smaller step also works.

The adversary does not know $\hreg$, so it checks each probe instead, a test
that we call \emph{certification}: it applies the detection test of
Section~\ref{sec:noise} to the probe's segment, from $x$ to $x+\Delta$, and
keeps the probe only if no boundary is detected, $|D| \le 4\epsnn$.

In short, detection requires $h \ge \hdet$ and certification $h \le \hreg$
(Table~\ref{tab:h-conditions}): the noise pushes the step up, and the geometry
of the regions pushes it down.

\subsection{The integer frame}
\label{sec:integer-frame}

The noise of the oracle corrupts the linear
equations that the discrete relation~\eqref{eq:discrete-relation} gives on a
weight row. Solving them returns noisy weights, and this error accumulates and propagates:
the next layers are probed through the layers already extracted, so an error on
one weight corrupts everything that follows. Xu et al.~\cite{xu2026finiteprecision} showed that a \texttt{float32} oracle
raises the error floor of signature recovery, and observed that the errors of
the layers already extracted can accumulate with depth. Weight quantization
gives the adversary a way to stop this accumulation. A quantized weight can only take a few values, the multiples of a
quantization scale, so the weights of a layer lie on a finite set, a lattice.
Instead of estimating a weight as a real number, we search for its exact value
in this set. If the noise is small enough to select the right value, the error
on the weight is exactly zero.

\begin{figure}[!t]
  \centering
  \includegraphics[width=0.6\linewidth]{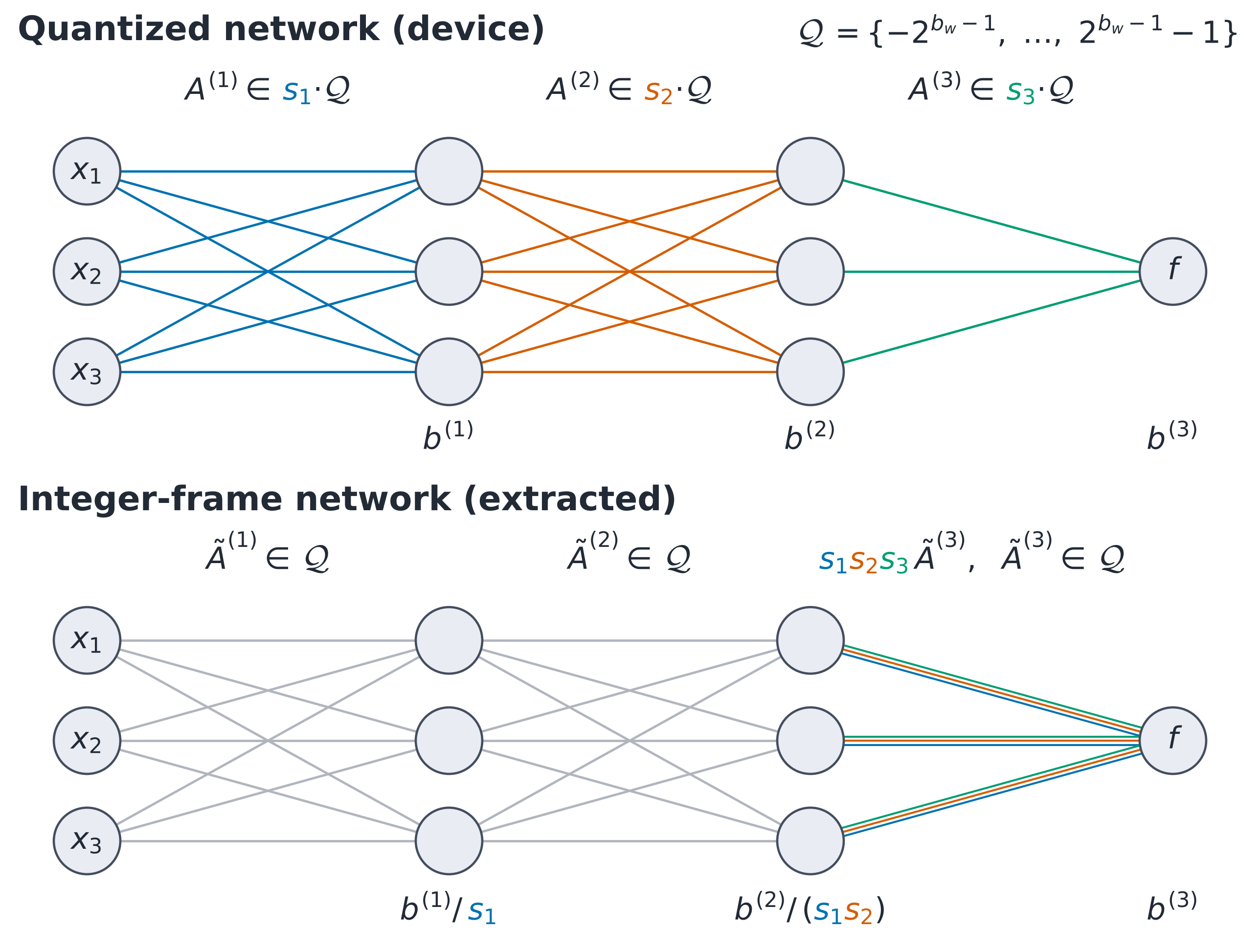}
  \caption{The integer-frame network. Top: the quantized network, whose layer-$i$
  weights lie on a lattice of scale $s_i$.
  Bottom: the integer-frame network, which computes the same function, with
  integer weights $\tilde A^{(i)}$ and the scales absorbed in the biases and in the
  output layer.}
  \label{fig:integer-frame}
\end{figure}

This requires knowing the set, which depends on the quantization scale, and the
adversary does not know the scale. We therefore rewrite the network as an
equivalent one whose hidden weights are integers, which gives the set of
possible weights without knowing any scale. Write the weights of layer $i$ as
$A^{(i)} = s_i\,\tilde A^{(i)}$, with one scale $s_i > 0$ per layer (per-tensor
quantization, Section~\ref{sec:setting}) and the entries of $\tilde A^{(i)}$ in the
lattice $\mathcal{Q} = \{-2^{b_w-1},\dots,2^{b_w-1}-1\}$ of the integers of
$b_w$ bits, and let $s_{1:i} = s_1 \cdots s_i$. The ReLU is positively
homogeneous, $\sigma(s\,\cdot) = s\,\sigma(\cdot)$ for $s > 0$, so each scale can be
taken out of its layer and pushed into the next one. By induction,
$\phi^{(i)}(x) = s_{1:i}\,\tilde\phi^{(i)}(x)$ with
\[
  \tilde\phi^{(i)}(x)
  = \sigma\bigl(\tilde A^{(i)}\,\tilde\phi^{(i-1)}(x) + b^{(i)}/s_{1:i}\bigr),
  \qquad
  \tilde\phi^{(0)}(x) = x,
\]
so the \emph{integer-frame network}
\[
\begin{split}
  \tilde\theta = \bigl(&\tilde A^{(1)}, b^{(1)}/s_{1:1}, \dots, \tilde A^{(L)},
  b^{(L)}/s_{1:L},\\
  &s_{1:L+1}\tilde A^{(L+1)}, b^{(L+1)}\bigr)
\end{split}
\]
computes $f_\theta$ exactly (Fig.~\ref{fig:integer-frame}): its hidden
weights are integers, and the scales are absorbed in its biases and in its
output layer. ReLU6 is handled in the same way: in layer $i$, the cap $6$
becomes $6/s_{1:i}$, which does not affect the decoding of the weights. The
oracle is unchanged: the integer frame changes how the adversary writes the
function it queries, not the answers it gets.

Extracting $\tilde\theta$ wins the game just as extracting $\theta$ does
(Section~\ref{sec:game}), so $\tilde\theta$ is what we extract. We write
$\tilde A_k^{(i)} = A_k^{(i)}/s_i$, the $k$-th row of $\tilde A^{(i)}$, for the
\emph{integer row} of the neuron $\eta_k^{(i)}$. Its entries lie in
$\mathcal{Q}$, a known finite set that does not depend on the unknown scales.

\subsection{Recovering the weights}
\label{sec:problem2}

We now show that we can use the discrete relation~\eqref{eq:discrete-relation} to create a system of equations identical to that of Carlini et al.~\cite{carlini2020}, associated with the
weight row $A_k^{(i)}$.  For exposition, we first assume full precision of activations, and hence no noise.

The adversary probes the neuron at several detected crossings of its boundary, in distinct linear regions.
For the $j$-th crossing, we write $x_j$ for its base point $x^+$ on the active
side, and call it a \emph{probe point}. We create $K_j$ independent instances of relation~\eqref{eq:discrete-relation} for $x_j$,
stacked as the columns of a matrix $\Delta_j$. These form the vector
$y_j = \Delta_j^\top P_j^\top \bigl(c_j A_k^{(i)}\bigr)$, where $P_j$ and $c_j$ are the
propagation matrix and the downstream gain of the neuron at $x_j$
(Section~\ref{sec:prelim}). This is the signature $c_j A_k^{(i)}$ of the
neuron seen through the known matrix $\Delta_j^\top P_j^\top$. While $c_j$ is unknown, it only scales the
signature: the projection $\Pi_j = \mathrm{Id} - \bar y_j \bar y_j^\top$, with
$\bar y_j = y_j/\norm{y_j}$, removes it and leaves the homogeneous constraint
$\Pi_j \Delta_j^\top P_j^\top A_k^{(i)} = 0$. Stacking one block per probe point gives
the \emph{recovery matrix}
\begin{equation}
  M \;=\;
  \begin{pmatrix}
    \Pi_1\, \Delta_1^{\top}\, P_1^{\top} \\
    \Pi_2\, \Delta_2^{\top}\, P_2^{\top} \\
    \vdots
  \end{pmatrix},
  \qquad M\,A_k^{(i)} = 0 ,
  \label{eq:recovery-matrix}
\end{equation}
whose kernel contains the weight row.
\label{sec:decoding}
\label{sec:row-validation}
Additionally, in the integer frame (Section~\ref{sec:integer-frame}), the
integer row $\tilde A_k^{(i)}$ is the weight row up to the scale $s_i$, so it is
an integer solution of the same system:
\[
  M \tilde A_k^{(i)} = 0, \qquad \tilde A_k^{(i)} \in \mathcal{Q}^{d_{i-1}}\setminus\{0\}.
\]

Without noise, this system can be solved directly. With a noisy oracle, the
adversary only gets a noisy matrix $\hat M$, and finding $\tilde A_k^{(i)}$
becomes an \emph{integer least-squares} problem: a least-squares problem whose
solution must be an integer vector. This problem is classical in global navigation satellite system (GNSS)
carrier-phase positioning~\cite{verhagen2005thesis}, and we adapt its standard
heuristic. In GNSS, the real-valued solution is a point, and the candidates
are the integer vectors close to it. Here the scale of $\tilde A_k^{(i)}$ is
unknown, so the real-valued solution $\hat w$ only gives a direction. The
candidates are integer vectors close to the line
$\{t\hat w : t \in \mathbb{R}\}$, which we then rank by their least-squares residuals and validate as in GNSS.

We generate the candidates by rounding the points $t\hat w$, for growing
$t > 0$, until they leave $\mathcal{Q}^{d_{i-1}}$:
\begin{equation}
  \mathcal{W}(\hat w)
  = \bigl\{ \operatorname{round}(t\hat w) : t>0 \bigr\} \cap \mathcal{Q}^{d_{i-1}} \setminus \{0\} .
  \label{eq:svd-candidate-set}
\end{equation}

We rank them by how badly they explain the measurements. If a candidate $w$
were the integer row $\tilde A_k^{(i)}$, each signature $y_j$ would be a
multiple of $Y_j w$, with $Y_j = \Delta_j^\top P_j^\top$, the multiple being
the unknown gain. We fit this multiple $\hat c_j(w)$ by least squares at each
probe point, and sum what is left:
\begin{equation}
  \mathrm{res}(w) = \sum_j
  \bigl\lVert y_j - \hat c_j(w)\,Y_j w \bigr\rVert_2^2 .
  \label{eq:profile-residual}
\end{equation}
Here $\hat c_j(w) = (Y_j w)^\top y_j / \lVert Y_j w\rVert_2^2$ projects
$y_j$ onto the line spanned by $Y_j w$, so $\mathrm{res}(w)$ sums the squared
distances of the signatures to these lines. Replacing $w$ by $\lambda w$,
$\lambda \neq 0$, divides each fitted gain by $\lambda$ and leaves every
distance unchanged: $\mathrm{res}$ scores a direction, not one of its
representatives.
For the true row, only noise is left, so $\mathrm{res}$ is small. For a wrong
direction, the misfit adds to the noise, so $\mathrm{res}$ is large. We write
$\mathrm{res}_1 \le \mathrm{res}_2$ for the two smallest scores among
candidates of different directions.

The best candidate is not necessarily the true row. To decide whether to trust
it, we use the \emph{difference test} of GNSS: the best candidate is accepted
only if the second-best score exceeds its score by more than $\tau$ times the
variance~\cite[Eq.~(3.86)]{verhagen2005thesis}. Following the standard
approach, we estimate the variance by $\mathrm{res}_1/\nu$, the residual divided
by the redundancy~\cite[Eq.~(3.72)]{verhagen2005thesis}, where $\nu$ is the
number of equations left once the gains are fitted. For the true row,
$\mathrm{res}_1$ contains only noise, and this estimate is unbiased. If the best
candidate is wrong, $\mathrm{res}_1$ also contains its misfit: the estimate is
too large, and the test leans towards refusing. The best candidate is thus
accepted only if
\begin{equation}
  \mathrm{res}_2-\mathrm{res}_1 > \tau\,\frac{\mathrm{res}_1}{\nu},
  \label{eq:row-validation}
\end{equation}
and refused otherwise. A system too noisy to single out one candidate is thus
refused. The test also catches wrong measurements, such as noise above the
bound $\epsnn$ mistaken for a kink (Section~\ref{sec:noise}).

What matters is that the test never accepts a wrong row: an accepted row is
propagated to all the following layers, whereas a refused row only costs more
equations. We therefore set the threshold experimentally to a conservative
value, $\tau = 300$, since for the difference test only an empirically
determined critical value can be used~\cite[§3.5.2]{verhagen2005thesis}: in all our experiments, the test never accepted a wrong
row. This choice is heuristic, and bounding the probability of a wrong
acceptance is left as future work. A conservative threshold does not block
the attack, because the adversary controls the SNR through the step $h$. Xu et
al.~\cite{xu2026finiteprecision} show that the real-valued solution, here
$\hat w$, has a relative error of order
$\mathrm{cond}(\hat M)/\mathrm{SNR}$~\cite[Thm.~1]{xu2026finiteprecision},
where $\mathrm{cond}(\hat M)$ is the condition number of $\hat M$. The
condition number does not depend on the step $h$, while the SNR grows with it. As the SNR grows,
$\hat w$ gets closer to the direction of $\tilde A_k^{(i)}$. As the SNR increases, the gap
$\mathrm{res}_2-\mathrm{res}_1$ of the true row also grows compared with the
variance $\mathrm{res}_1/\nu$: relative to the signal, the noise shrinks, but
not the misfit of the wrong direction, which makes up the gap. A large enough
step thus makes the true row pass even the conservative threshold. Decoding
therefore puts a second lower bound on the step
(Table~\ref{tab:h-conditions}): we call the smallest step at which the true
row is found and accepted with high probability the \emph{rounding step}
$\hround$.

An accepted row is exact (Section~\ref{sec:integer-frame}); only the biases
and the last layer are estimated (Section~\ref{sec:bias}).

\subsection{Recovering the biases and the last layer}
\label{sec:bias}
Once the weight row of a neuron is decoded, its bias follows from the position
of its boundary, where the preactivation vanishes, as in the original
attack~\cite{carlini2020}. Detection only brackets the boundary, so we
interpolate its position (Fig.~\ref{fig:reading-kink}).

\label{sec:last-layer}
The last layer is estimated as in the original attack~\cite{carlini2020}. In
the integer frame (Section~\ref{sec:integer-frame}), the output is affine in
the activations of the last hidden layer, which the adversary computes offline,
so a least-squares fit on at least $d_L + 1$ random queries gives its weights and
bias, together with the product of the scales $s_{1:L+1}$
(Section~\ref{sec:integer-frame}). Unlike the hidden layers, the last layer
is only estimated: more queries average the oracle noise down, within the
tolerance $\mathrm{tol}$ of the functional-equivalence score
(Section~\ref{sec:funceq}).

\subsection{Sign recovery}
\label{sec:sign-recovery}
The previous stages recover each neuron only up to its sign. Sign recovery
depends on the setting.

In the \texttt{float32} setting, we reuse the Neuron Wiggle of Canales-Mart{\'i}nez et
al.~\cite{canales2024}, in the improved form of Zhang et
al.~\cite{zhang2026ppml}. Along a direction $v$, chosen to make the
contribution of the target neuron as large as possible compared to that of the
other neurons, the output has a slope $m^+$ on the side of the boundary where
the neuron is active, and $m^-$ on the side where it is inactive. Both contain
the contribution of the other neurons, but only $m^+$ contains that of the
target neuron, so the side with the larger $|m|$ is most likely the active
one, and is voted as such. The votes of several directions and points are
combined by majority, and Zhang et al.\ give the probability that a vote is
correct and when to stop voting.

In our setting, the oracle is noisy, so a slope is only measured with an error
that can exceed the gap between $m^+$ and $m^-$. We measure each slope over a
length $T$, which we can increase as long as the measurement stays in the
linear region of its side. Let $\bar v = v/\norm{v}$, and let $x^+$ and $x^-$
be two points on the active and the inactive side. On each side
$\omega \in \{+,-\}$, the adversary computes
\[
  \begin{split}
  \hat m^\omega &= \omega\,\frac{\mathcal{O}(x^\omega + \omega\,T\,\bar v)
             - \mathcal{O}(x^\omega)}{T} \\
  &= m^\omega + \omega\,\frac{e(x^\omega + \omega\,T\,\bar v) - e(x^\omega)}{T}.
  \end{split}
\]
The true slope $m^\omega$ does not depend on $T$. The error is a difference of
two oracle errors, each at most $\epsnn$, divided by $T$, so
$|\hat m^\omega - m^\omega| \le 2\epsnn/T$: the longer the segment, the
smaller the noise, as for the signatures. This gives a certificate.

\begin{proposition}[Certified vote]
\label{prop:certified-vote}
If the queries stay in the two linear regions on each side of the boundary and
$\bigl|\,|\hat m^+| - |\hat m^-|\,\bigr| > 4\epsnn/T$, the measured vote equals the
noise-free vote.
\end{proposition}
The proof is given in Appendix~\ref{app:float32-sign}. The certificate uses
only $\epsnn$, $T$ and the measurements, and assumes nothing about the noise
beyond the bound $|e(x)| \le \epsnn$. The only upper limit on the length $T$
is thus the regularity step $\hreg$, since the queries must stay in the linear
regions of the proposition.

We therefore count a vote only when it is certified, and discard the others.
Every counted vote is then exactly a vote of the noise-free setting, so we
inherit the direction, the correctness and the voting rule of Zhang et al. To
certify a vote, the segment starts short and its length is adjusted from the
measured gap, while the probe certification of Section~\ref{sec:problem3}
checks that the queries stay in their regions
(Appendix~\ref{app:float32-sign}). We do not report any new result for the
sign, since we inherit those of Zhang et al.~\cite{zhang2026ppml}.
Table~\ref{tab:attack-time} only shows the sign complexity of our
\texttt{float32} attacks.

\label{sec:sign}
In the \texttt{int16} setting, the method developed in Section~\ref{sec:validate}
to detect a boundary also
detects the second boundary of a ReLU6 neuron, which lies only on its positive
side and thus reveals the sign. The results of sign recovery in the \texttt{int16} setting are given in
Table~\ref{tab:attack-time-sign}.

\subsection{The window of attackability}
\label{sec:window}
The step $h$ is the one parameter that the adversary chooses and on which
detection, certification and decoding all depend. Larger steps beat the noise,
but smaller steps keep the probes inside their regions, so a step that suits
one stage may break another. Whether a step exists that suits them all decides
if the extraction is possible at all, before any question of cost.

Table~\ref{tab:h-conditions} collects the conditions on $h$ met in this
section. The step must lie in their intersection, which we call the
\emph{window of attackability},
\begin{equation}
  \begin{gathered}
  \Wh = \bigl[\,h_{\min},\; \hreg\,\bigr],\\
  h_{\min} = \max\bigl(\hdet,\; \hround\bigr).
  \end{gathered}
  \label{eq:window}
\end{equation}
The noise gives the lower bounds: the step must be large enough for the SNR to
be good. The geometry gives the upper bound: the step must be small enough for
the probes to stay in their regions. Any step $h \in \Wh$ works. If the window
is empty, $h_{\min} > \hreg$, no step satisfies all the requirements, and
the attack fails whatever its query budget.

\begin{figure}[!t]
  \centering
  \includegraphics[width=0.65\linewidth]{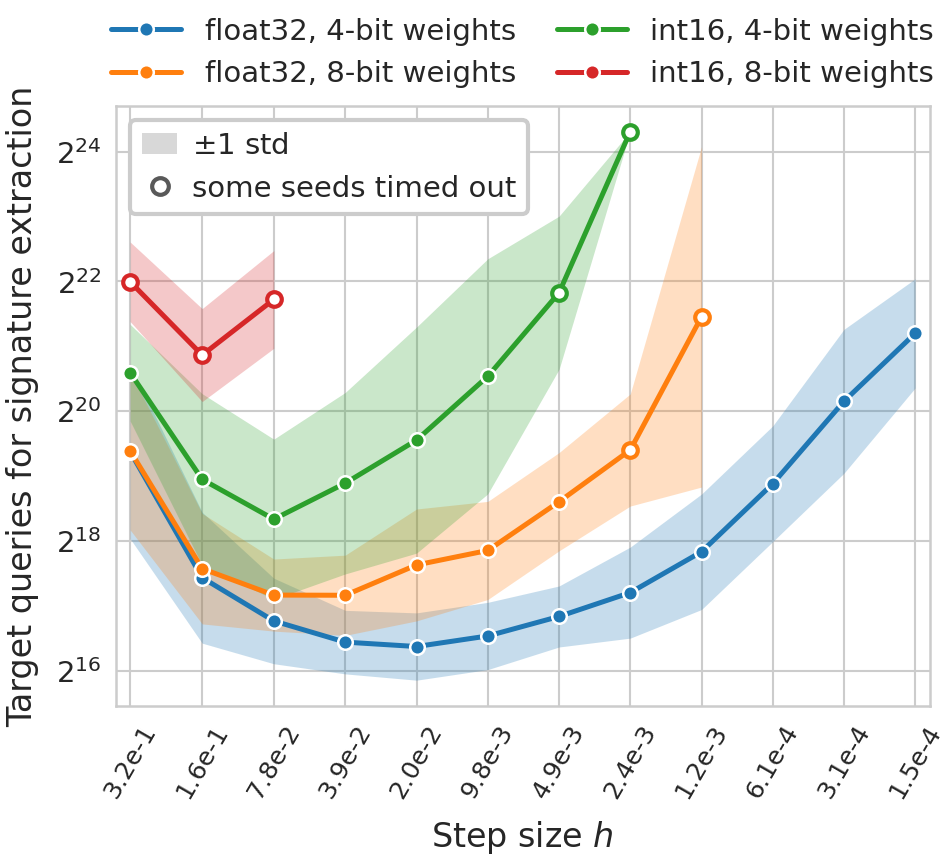}
  \caption{The window of attackability. Experimental target queries for signature extraction against
  the step size $h$, on a $64\text{-}16\text{-}16\text{-}1$ network over
  $10$ seeds, with \texttt{float32} or \texttt{int16} activations and 4- or 8-bit
  weights. Bands show $\pm 1$ standard deviation; open markers indicate that
  some seeds timed out.}
  \label{fig:window}
\end{figure}

\begin{wraptable}{r}{0.54\linewidth}
\centering
\footnotesize
\caption{The conditions on the step $h$, collected from the stages of the
extraction.}
\label{tab:h-conditions}
\begin{tabular}{@{}p{2.5cm}p{2.5cm}l@{}}
\toprule
Stage & Limited by & Admissible steps \\
\midrule
Detection (\S\ref{sec:problem1}) & noise vs.\ kink & $h \ge \hdet$ \\
Certification (\S\ref{sec:problem1}) & region geometry & $h \le \hreg$ \\
Decoding (\S\ref{sec:problem2}) & noise in the equations & $h \ge \hround$ \\
\bottomrule
\end{tabular}
\end{wraptable}
The window is a property of the target, not of the attack, which is why it
differs from one setting to another (Fig.~\ref{fig:window}). The activation
precision sets the noise level $\epsnn$, and thus the lower end of the window,
which is higher in \texttt{int16} than in \texttt{float32}. The bit-width of
the weights raises $\hround$: 8-bit weights need a higher SNR than 4-bit
weights to be told apart. The architecture sets the size of the linear
regions, and thus the upper end $\hreg$. The window is therefore widest for
\texttt{float32} with 4-bit weights and narrowest for \texttt{int16} with
8-bit weights, where some seeds time out at every step. We therefore report
\texttt{int16} only with 4-bit weights. The window is nonempty in both settings
of Table~\ref{tab:configs}. If we decrease the precision to \texttt{int8}
activations, the attack fails for all step sizes.

\begin{figure}[!t]
  \centering
  \includegraphics[width=\linewidth]{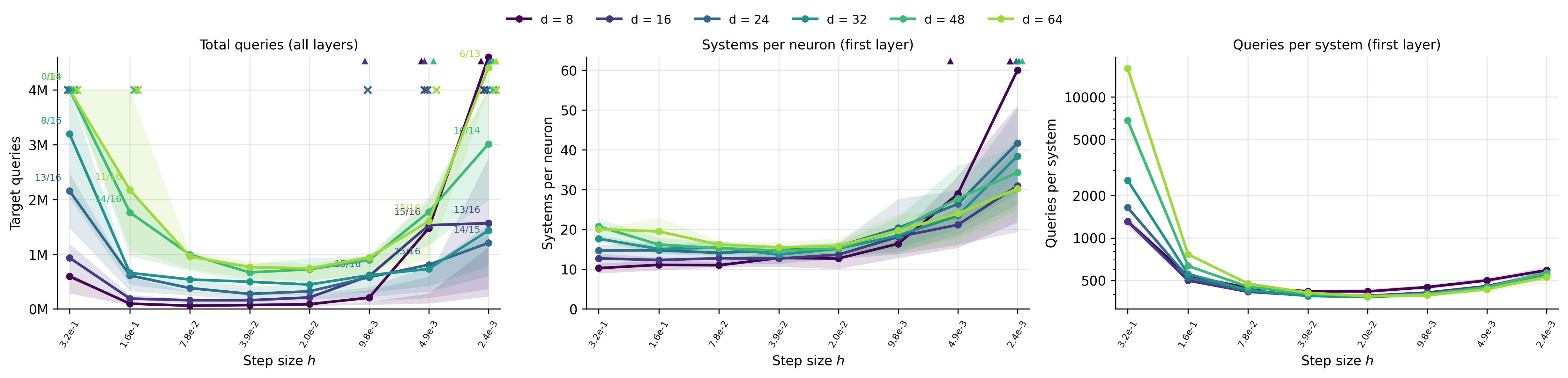}
  \caption{The cost law~\eqref{eq:cost-law} factor by factor, on \texttt{float32}
  $64\text{-}d\text{-}d\text{-}1$ networks with 8-bit weights and hidden
  widths $d$ from 8 to 64, against the step size $h$. Left: total
  number of queries. Middle and right: systems per neuron and queries per
  system, measured on the first layer. Mean and 25--75\% range over seeds;
  crosses are timed-out runs, and the labels give
  the fraction of runs that finished.}
  \label{fig:qwsd}
\end{figure}

Inside the window every step works, but not at the same cost.
Fig.~\ref{fig:window} shows that the query complexity varies a lot with $h$:
the cost is U-shaped, with a nearly flat minimum over a range of steps in the
middle of the window.
To see where this shape comes from, we decompose the cost. Empirically, the
expected number of queries is well approximated by
\begin{equation}
  \begin{split}
  \mathbb{E}[\#\text{queries}] &\approx \#\text{neurons} \cdot
  \mathbb{E}[\#\text{systems per neuron}] \\
  &\quad\cdot \mathbb{E}[\#\text{queries per system}],
  \end{split}
  \label{eq:cost-law}
\end{equation}
where the queries of a system are those of
the search for a boundary and of the collection of equations. The two factors
depend on $h$ in opposite ways (Fig.~\ref{fig:qwsd}).
\begin{itemize}
  \item The \emph{queries per system} push the cost up on the side of the large steps, on
        the left of Fig.~\ref{fig:window}: they explode when the step is too
        large, and stop dropping at a step $h_{\mathrm{hi}}$. They reflect the
        stages that find a boundary and certify the probes, and so act as an approximation for the condition
        $h \le \hreg$.
  \item The \emph{systems per neuron} drive the cost on the side of the small steps: they
        increase when too much noise enters the equations, below a step
        $h_{\mathrm{lo}}$. They reflect the decoding of the weights, and so
        act as an approximation for the condition $h \ge \hround$.
\end{itemize}
Between $h_{\mathrm{lo}}$ and $h_{\mathrm{hi}}$ both factors are low, and the cost is
on a plateau.

The adversary finds the plateau with a small experiment run before the attack,
on the first layer alone. This layer is the only one that can be attacked
without having extracted anything first, since its input is the query itself,
so the experiment is cheap. In our experiments, it is also a faithful proxy:
the plateau of the
first layer (Fig.~\ref{fig:qwsd}, middle and right) is that of the total
complexity (left). This is expected, since a given step yields a similar SNR
in all layers, allowing us to select the query step before extracting the
deeper layers.

Starting from a large step, the adversary halves it repeatedly and measures, at
each step, the queries per system and the systems per neuron. As the step
shrinks, the queries per system first drop, then stop dropping at
$h_{\mathrm{hi}}$; further down, the systems per neuron start to increase at
$h_{\mathrm{lo}}$. The search stops there, or earlier if the queries per
system rise again: below $\hdet$, boundaries are no longer detected, and
finding one costs more queries. Any step between the stopping point and
$h_{\mathrm{hi}}$ is on the plateau, and we take one in the middle. Choosing $h$ without an
experiment is left as future work.

\section{Increasing Depth with Weight Quantization}
\label{sec:bruteforce}
The attack of Section~\ref{sec:precision} works with \texttt{float32} and
\texttt{int16} oracles, but it does not go deep. Beyond four hidden layers, it
can no longer recover signatures with a reasonable budget (red curve of Fig.~\ref{fig:depth-compare}). Rather than a consequence of reduced precision, this is a limitation of the extraction of weights itself~\cite{foerster2024}, inherent to the attack of Carlini et
al.~\cite{carlini2020}, which stalls at the same depth.

To see why, recall how the weights of a layer are recovered. Once the first
$i-1$ layers are known, the attack detects boundaries of a neuron of layer $i$,
stacks the resulting equations into the recovery matrix, and reads the weight
row off its kernel (Section~\ref{sec:problem2}). This only works if the kernel
is a single line, which holds in shallow networks. In deep networks, the kernel
can have a higher dimension, and collecting more equations does not
reduce it. The attack then cannot single out the row (correct direction), and the extraction stops
at this layer.

This section pushes this limit back with weight quantization. For some coordinates
of the weight row, which we call \emph{dead}, it is impractical to collect useful equations,
which is what makes the kernel too large; the other coordinates can still be recovered
exactly (Section~\ref{sec:dead}). A dead coordinate is a quantized weight, so
it takes one of $2^{b_w}$ known values and can be guessed
(Section~\ref{sec:weightquant}). A guess is checked by testing whether the
output of the target bends where the guess predicts
(Section~\ref{sec:validate}). We further place  the test so that the dead
coordinates are guessed one at a time, which makes the cost linear instead of
exponential in their number (Section~\ref{sec:bf-tricks}). Throughout, the
neuron under attack is $\eta_k^{(i)}$.

\subsection{Dead coordinates}
\label{sec:dead}
The weight $A_{k,p}^{(i)}$ multiplies the activation of the neuron
$\eta_p^{(i-1)}$ of the layer below, which we call neuron $p$ for short. If this
neuron is off at every probe point $x_j$ of the target neuron, it outputs zero in
every measurement, so $A_{k,p}^{(i)}$ does not appear in the recovery matrix $M$
of~\eqref{eq:recovery-matrix} and cannot be recovered from it. We have observed dead neurons from three hidden layers on in our experiments, matching the intuition that boundaries of deep neurons, which are bent in the input space, are more likely to be (almost) fully contained in the off-side of some previous layer's neuron.

\begin{definition}[Dead coordinate]
\label{def:dead}
The coordinate $p$ of the weight vector $A_k^{(i)}$ is \emph{dead} if
the neuron $\eta_p^{(i-1)}$ whose activation it multiplies is inactive at
every probe point, that is $I^{(i-1)}(x_j)_{pp} = 0$ for all $j$. We write
$B$ for the set of dead coordinates, and $F = \{1,\dots,d_{i-1}\}\setminus B$
for the live ones.
\end{definition}
The adversary knows $B$: the layers below the target are extracted, so it can
compute the activation pattern of layer $i-1$ at each probe point.

\begin{proposition}
\label{prop:dead}
For every $p\in B$, the $p$-th column of $M$ is zero: $M\mathbf{1}_p = 0$.
\end{proposition}
\begin{proof}
The matrix $M$ is built from the propagation matrices $P_j$ of the probe
points,
\begin{equation}
  \ker(M) \;=\; \bigcap_j \ker\bigl(\Pi_j \Delta_j^{\top} P_j^{\top}\bigr)
  \;\supseteq\; \bigcap_j \ker\bigl(P_j^{\top}\bigr) ,
  \label{eq:stack-is-intersection}
\end{equation}
and $P_j^\top$ ends with the factor $I^{(i-1)}(x_j)$, whose $p$-th diagonal
entry is zero since $\eta_p^{(i-1)}$ is inactive at $x_j$. Hence
$P_j^\top \mathbf{1}_p = 0$ for every $j$, and $\mathbf{1}_p \in \ker(M)$
by~\eqref{eq:stack-is-intersection}.
\end{proof}
Two consequences follow. A single dead coordinate is enough to
make $\ker \Mp$ larger than a line. Simply collecting more probe points is unlikely to effectively reduce the kernel, since the useful points, in regions where $p$ is active, can be rare.

\label{sec:split}
The dead coordinates do not prevent the recovery of the remaining weights of $\eta_k^{(i)}$. Let $\Mf$ be the submatrix of $\Mp$ made of the columns indexed by the
live coordinates $F$, that is, $\Mp$ without the columns of the dead
coordinates. For $w$ defined on $F$, write $(w,0)$ for the vector equal to $w$
on $F$ and to zero on $B$.

\begin{proposition}
\label{prop:split}
\[
  \ker \Mp \;=\; \underbrace{\spn\{\mathbf{1}_p : p\in B\}}_{\text{dead part}}
  \;\oplus\; \underbrace{\bigl\{(w,0) : w\in\ker\Mf\bigr\}}_{\text{live part}},
\]
and the live part contains the weight vector restricted to the live coordinates,
$(\Ak|_F, 0)$.
\end{proposition}
\begin{proof}
Since the columns of $\Mp$ of the dead coordinates are zero
(Proposition~\ref{prop:dead}),
$\Mp w = \Mf\, w|_F$ for every $w$. So $w\in\ker \Mp$ exactly when
$w|_F\in\ker\Mf$, whatever $w|_B$ is. The two parts are supported on the
disjoint sets $B$ and $F$, so the sum is direct. Taking $w = \Ak$ gives
$\Mf\,\Ak|_F = \Mp\Ak = 0$.
\end{proof}
The two parts behave very differently. The dead part causes the bottleneck of the original
attack~\cite{carlini2020}, and must be found by other means. The live part, in
contrast, shrinks to the weight as the probe points spread over the boundary
(Appendix~\ref{app:live}). Instead of waiting for the whole kernel of $\Mp$ to
be a line, which may never happen, we only wait for the live part $\Mf$ to be a line, i.e., $\ker\Mf = \spn\big(\Ak|_F\big)$.
\label{sec:outcome}
Once this holds, the kernel of $\Mf$ gives a vector $\hAk$, with
\[
  \hAk|_F = \lambda\, \Ak|_F \quad\text{for some }\lambda\neq 0 \,,
\]
and with zero on $B$.
In the integer frame (Section~\ref{sec:integer-frame}), the hidden weights are
integers of the lattice $\mathcal{Q}$, so decoding $\hAk|_F$ as in
Section~\ref{sec:row-validation} returns the integer weights of the live
coordinates, with no error. The live coordinates $\Ak|_F$ are thus recovered
exactly, and only the dead coordinates $\Ak|_B$ remain unknown.

\subsection{Brute-forcing the dead coordinates}
\label{sec:weightquant}
What remains unknown is very structured. We know which coordinates are
missing, the set $B$, and, since the network is in the integer frame
(Section~\ref{sec:integer-frame}), we know which values they can take: the
$2^{b_w}$ integers of $\mathcal{Q}$. The dead coordinates can therefore be
guessed. Section~\ref{app:beyond-quant} discusses why this relies on weight
quantization.

\label{sec:candidates}
A \emph{candidate} keeps the live coordinates of $A_k^{(i)}$, already
recovered exactly (Section~\ref{sec:outcome}), and fills in the dead ones with
guesses in $\mathcal{Q}$. E.g., with $d_{i-1} = 4$ and $B = \{3,4\}$:
\[
  \underbrace{
  \begin{pmatrix} A^{(i)}_{k,1} \\ A^{(i)}_{k,2} \\ 0 \\ 0 \end{pmatrix}
  }_{\hat{A}_k^{(i)}}
  \quad\longmapsto\quad
  \underbrace{
  \begin{pmatrix} A^{(i)}_{k,1} \\ A^{(i)}_{k,2} \\ \star \\ \star \end{pmatrix}
  }_{\text{a candidate}} ,
\]
each $\star$ ranging over $\mathcal{Q}$ independently. With $|B|$ dead
coordinates, the candidates form the set
\begin{equation}
  \begin{gathered}
  \mathcal{W}_B = \bigl\{\, w : w|_F = \hat A_k^{(i)}|_F,\
    w_p \in \mathcal{Q} \text{ for } p \in B \,\bigr\},\\
  |\mathcal{W}_B| = 2^{|B|\, b_w} .
  \end{gathered}
  \label{eq:candidates}
\end{equation}

A candidate can be tested, because it predicts where the output of the target model should
bend. Used in place of the row $A_k^{(i)}$, a candidate $w \in \mathcal{W}_B$
gives the preactivation
\[
  z_w(x) = w \cdot \phi^{(i-1)}(x) + b_k^{(i)},
\]
where $\phi^{(i-1)}(x)$ is the vector of activations of layer $i-1$, with entries
$\phi_p(x)$ (Section~\ref{sec:prelim}). The adversary can evaluate $z_w$: the
layers below the target are extracted, and the bias $b_k^{(i)}$ is the same
for every candidate.
It follows from the live coordinates alone at any probe point, where the dead
neurons are off. The candidate thus predicts a boundary, the set
of points where $z_w(x) = 0$. Among all the boundaries predicted by
the candidates, only one exists in the target: that of the true weight, across
which the output of the target bends.

\subsection{Validating a candidate}
\label{sec:validate}
\label{sec:validation}
The adversary must therefore test whether the output of the target bends on the
boundary predicted by a candidate $w$. The second
difference~\eqref{eq:second-diff} already detects a kink, but it only tells
whether \emph{some} kink lies in a step. It thus tests one candidate per
measurement, whereas the boundaries of many candidates may cross the same
step. We want the same queries to test all of them at once.

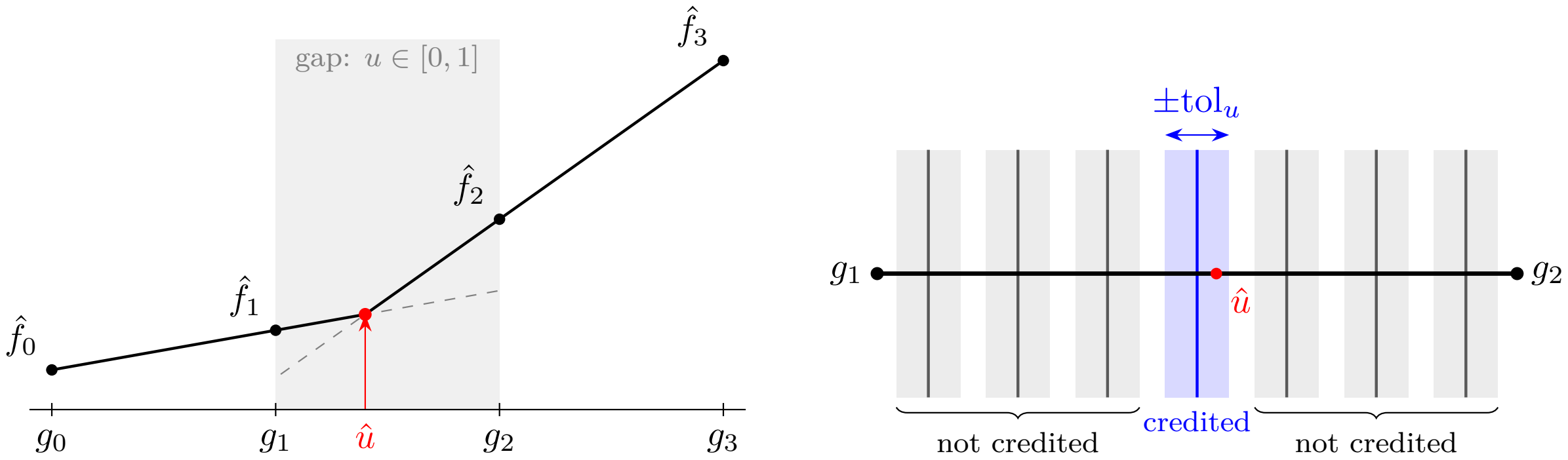
\begin{figure}[!t]
  \centering
  \begin{subfigure}[b]{0.48\linewidth}
    \centering
    \resizebox{\linewidth}{!}{%
\begin{tikzpicture}[x=2.2cm,y=1.3cm,>=Stealth]
  \coordinate (P0) at (0,0.50); \coordinate (P1) at (1,0.80);
  \coordinate (K)  at (1.4,0.92);
  \coordinate (P2) at (2,1.64); \coordinate (P3) at (3,2.84);
  \fill[gray!12] (1,0.2) rectangle (2,3.0);
  \node[gray,font=\scriptsize] at (1.5,2.85) {gap: $u\in[0,1]$};
  \draw[dashed,gray] (P1) -- (2,1.10);
  \draw[dashed,gray] (P2) -- (1,0.44);
  \draw[thick] (P0) -- (P1) -- (K) -- (P2) -- (P3);
  \foreach \p/\i in {P0/0,P1/1,P2/2,P3/3}{
    \fill (\p) circle (1.6pt);
    \node[above left,font=\small] at (\p) {$\hat f_\i$};}
  \fill[red] (K) circle (1.8pt);
  \draw[red,->] (1.4,0.2) -- (K);
  \node[red,below,font=\small] at (1.4,0.2) {$\hat u$};
  \draw (-0.1,0.2) -- (3.1,0.2);
  \foreach \i in {0,1,2,3}{
    \draw (\i,0.25) -- (\i,0.15) node[below,font=\small] {$g_\i$};}
\end{tikzpicture}}
    \caption{Measuring where the output bends.}
    \label{fig:reading-kink}
  \end{subfigure}\hfill
  \begin{subfigure}[b]{0.48\linewidth}
    \centering
    \resizebox{\linewidth}{!}{%
\begin{tikzpicture}[x=6.2cm,y=1.2cm,>=Stealth]
  \foreach \u in {0.08,0.22,0.36,0.64,0.78,0.92}{
    \fill[gray!15] (\u-0.05,-1) rectangle (\u+0.05,1);
    \draw[gray!70!black,thick] (\u,-1) -- (\u,1);}
  \fill[blue!15] (0.45,-1) rectangle (0.55,1);
  \draw[blue,thick] (0.5,-1) -- (0.5,1);
  \draw[blue,<->] (0.45,1.12) -- (0.55,1.12);
  \node[blue,above,font=\small] at (0.5,1.15) {$\pm\mathrm{tol}_u$};
  \draw[very thick] (0,0) -- (1,0);
  \fill (0,0) circle (1.8pt) node[left,font=\small] {$g_1$};
  \fill (1,0) circle (1.8pt) node[right,font=\small] {$g_2$};
  \fill[red] (0.53,0) circle (1.6pt) node[below right,font=\small] {$\hat u$};
  \node[below,font=\scriptsize,blue] at (0.5,-1) {credited};
  \draw[decorate,decoration={brace,mirror,amplitude=3pt}]
    (0.03,-1.08) -- (0.41,-1.08)
    node[midway,below=3pt,font=\scriptsize] {not credited};
  \draw[decorate,decoration={brace,mirror,amplitude=3pt}]
    (0.59,-1.08) -- (0.97,-1.08)
    node[midway,below=3pt,font=\scriptsize] {not credited};
\end{tikzpicture}}
    \caption{Testing many candidates with one measurement.}
    \label{fig:reading-step}
  \end{subfigure}
  \caption{Locating the kink and crediting candidates.}
\end{figure}

Instead of asking \emph{whether} the output bends, we ask \emph{where}. The
adversary queries the target at four grid points $g_0,\dots,g_3$, one step
apart along a diagonal, placed so that the kink predicted by the candidates
lies in the middle step $[g_1,g_2]$ (Fig.~\ref{fig:reading-kink}). From the
four outputs $\hat f_r$ it forms the rises $\delta_r=\hat f_{r+1}-\hat f_r$, and computes
\[
  \hat u = \frac{\delta_1 - \delta_2}{\delta_0 - \delta_2} .
\]
This is the position of the kink inside the middle step, from $0$ at $g_1$ to
$1$ at $g_2$. Indeed, let $u$ be this position. The first step lies
entirely on the left of the kink and the last one entirely on the right, so
$\delta_0$ and $\delta_2$ are the rises per step on each side. The middle step
follows the left slope over a fraction $u$ of its length and the right slope
over the rest, so $\delta_1 = u\,\delta_0 + (1-u)\,\delta_2$.
Solving for $u$ gives $u = \hat u$. Without noise, $\hat u$ is thus exactly
the position of the kink, whatever the affine background: it is where the two
arms, extended, meet (Fig.~\ref{fig:reading-kink}).

This is what lets one measurement test several candidates. Each candidate $w$
predicts its own position $u_w$ for the kink, which the adversary computes
offline. To overcome noise, we let several measurements take a vote. A measurement \emph{credits} $w$ when the measured position falls
within a tolerance of the prediction, $|\hat u-u_w|\le\mathrm{tol}_u$
(Fig.~\ref{fig:reading-step}). Every candidate
whose predicted kink lies in the step is compared to the same $\hat u$, so the
four queries are shared by all of them.
A measurement credits a candidate $w$ with the true kink with a probability $\mathrm{proba}_{\mathrm{true}}$. If the kink is not there,
the output is affine where $w$ expects a kink, $\hat u$ is a ratio of two
noise terms, and $w$ is credited only by chance, with a probability
$\mathrm{proba}_{\mathrm{rand}}$, much smaller than $\mathrm{proba}_{\mathrm{true}}$
(Appendix~\ref{app:credit}). One measurement
is not enough to tell the two cases apart, and the two possible mistakes are
not equally serious: accepting a wrong value breaks the correctness of the
attack, whereas rejecting the true one only costs queries. The adversary
therefore repeats the measurement on fresh diagonals, and combines the
outcomes with Wald's sequential probability ratio test~\cite{wald1945}: each
credit raises a score, each miss lowers it, and the candidate is accepted only
when the score reaches a bar that a wrong value reaches with probability at
most $\alpha=10^{-9}$, assuming Gaussian noise (Appendix~\ref{app:test}).

\subsection{Reducing the complexity of the brute force}
\label{sec:bf-tricks}
With this validation, the dead coordinates can be found by exhaustive search:
the adversary tests the candidates of $\mathcal{W}_B$ until one is accepted. But
with 8-bit weights and only $|B|=4$ dead coordinates, there are already
$2^{32}$ candidates.

\begin{figure}[!t]
  \centering
  \includegraphics[width=0.85\linewidth]{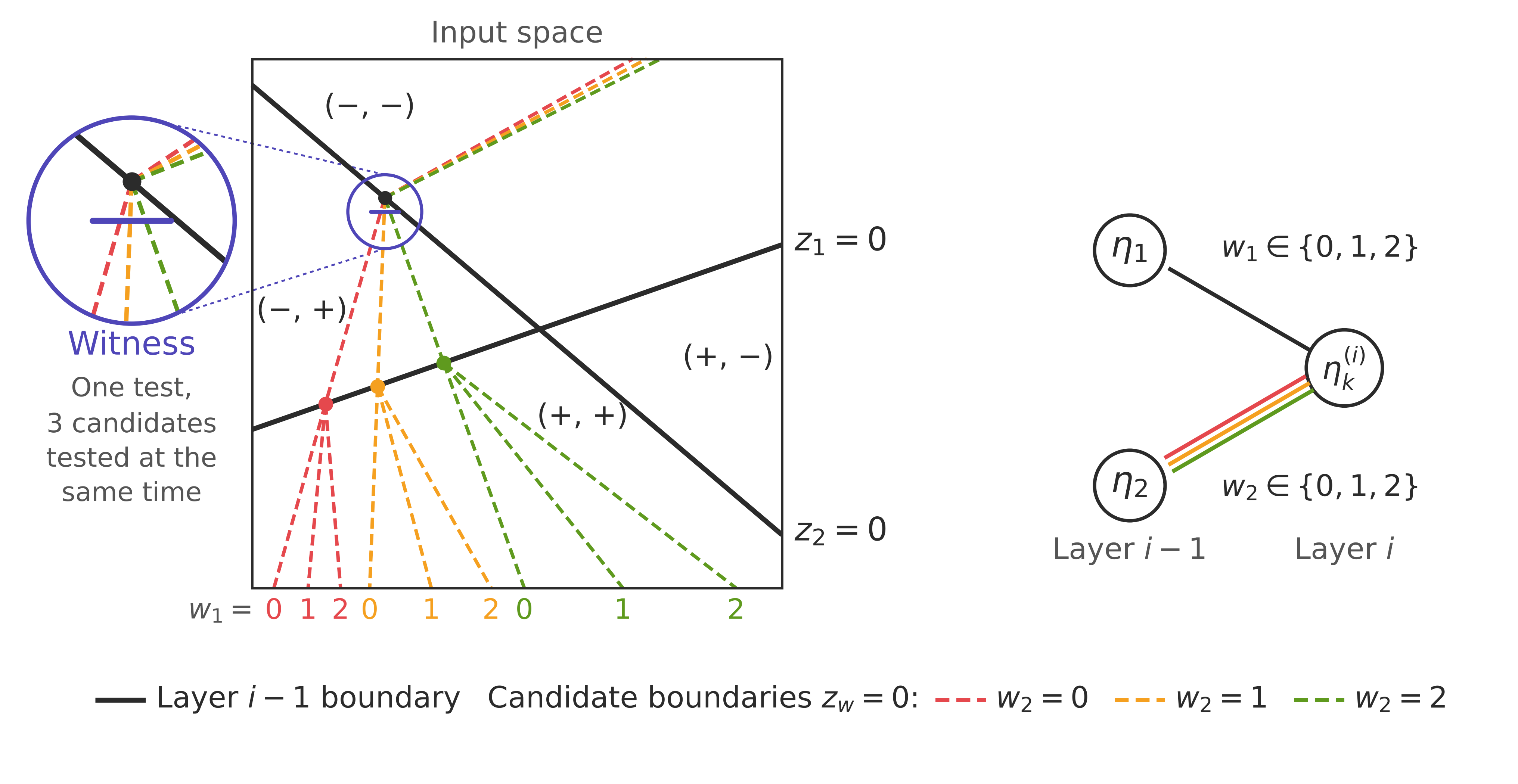}
  \caption{Brute force on two dead coordinates. Left: the input space, split into four
  regions by the boundaries $z_1=0$ and $z_2=0$ of layer $i-1$; dashed
  lines are the candidate boundaries of the target neuron $\eta_k^{(i)}$, colored by
  $w_2$ and labeled by $w_1$. Right: $\eta_k^{(i)}$ and its two unknown weights
  $w_1, w_2 \in \{0,1,2\}$.}
  \label{fig:layer-boundaries}
\end{figure}

\label{sec:untangle}
The factor $2^{|B| b_w}$ comes from guessing all the dead coordinates together.
This is not necessary: they can be guessed one at a time. To see why, split
the preactivation of the target (Section~\ref{sec:candidates}) along the live
and the dead coordinates:
\begin{equation}
  z(x) = \underbrace{\sum_{p \in F} A^{(i)}_{k,p}\, \phi_p(x)
             + b_k^{(i)}}_{\text{known}}
  + \underbrace{\sum_{p \in B} A^{(i)}_{k,p}\, \phi_p(x)}_{\text{unknown}} .
  \label{eq:preact-split}
\end{equation}
The first part is known. Each unknown weight $A^{(i)}_{k,p}$ appears only
multiplied by the activation $\phi_p(x)$ of its dead neuron $p$, so where this
neuron is off, $\phi_p(x)=0$ and the weight has no effect on $z$. Consider a
point $x$ where neuron $p$ is on and all the other dead neurons are off. Near
$x$, the boundary depends on $A^{(i)}_{k,p}$ alone: candidates that differ only
on the other dead coordinates predict the same boundary there, and only the
$2^{b_w}$ values of $A^{(i)}_{k,p}$ need to be tested. We call such a point a
\emph{witness} for $p$, and place the measurement around it. By choosing its
witnesses, the adversary tests the dead coordinates one at a time
(Fig.~\ref{fig:layer-boundaries} shows this on two dead coordinates).

\label{sec:witness-opt}
Witnesses are found offline, on the adversary's own partial reconstruction, by
a \emph{witness optimizer}: it costs computation but no query. For a candidate
$w$ and a dead coordinate $p$, it looks for a point on the boundary predicted by
$w$ where neuron $p$ is on and the other dead neurons are off. Among such
points, it prefers one where neuron $p$ is barely on. There, changing
$A^{(i)}_{k,p}$ by one moves the preactivation by only $\phi_p(x)$, which is
small, so the boundaries predicted by the different values crowd into the same
grid step, and one measurement tests many of them at once.

\begin{definition}[Witness optimizer]
\label{def:optimizer}
The \emph{witness optimizer} takes a candidate $w$ and a dead coordinate
$p \in B$. It uses $w$ only through its preactivation $z_w(x)$, which is
computable offline from the extracted layers, and solves
\begin{equation}
  \begin{aligned}
    \arg\min_{x\in\mathcal{X}}\quad & z^{(i-1)}_p(x)
      && \\
    \text{s.t.}\quad & z_w(x) = 0
      && \text{(i)}\\
    & z^{(i-1)}_{p'}(x)\le0 \quad \forall p'\in B\setminus\{p\}
      && \text{(ii)}\\
    & z^{(i-1)}_p(x) > 0
      && \text{(iii)}
  \end{aligned}
  \label{eq:witness-opt}
\end{equation}
The optimizer returns the feasible point $x^\ast$ with the smallest
$z^{(i-1)}_p$ it finds, and reports a failure when no point satisfies the
constraints. Fig.~\ref{fig:layer-boundaries} shows the witness it finds on an example.
\end{definition}

Constraint (i) puts the witness on the boundary of the candidate, (ii)
switches off the other dead neurons, and (iii) keeps neuron $p$ on.
Problem~\eqref{eq:witness-opt} can be solved by a penalty method, descending
$z^{(i-1)}_p(x)$ plus a penalty for every violated constraint, with gradients
available in closed form from the reconstruction, or by random search.

\paragraph{Example.} Fig.~\ref{fig:layer-boundaries} illustrates the brute force on a toy example: a target neuron $\eta_k^{(i)}$
whose weights $w_1$ and $w_2$ on two dead neurons $\eta_1$ and $\eta_2$ of layer
$i-1$ are unknown, each in $\{0,1,2\}$ instead of the lattice $\mathcal{Q}$.
Write $z_1$ and $z_2$ for the preactivations of $\eta_1$ and $\eta_2$. The solid
lines are the boundaries $z_1=0$ and $z_2=0$, which split the input space into
four regions, labeled by the signs of $(z_1,z_2)$, a neuron being on when its
sign is $+$. The dashed lines are the boundaries predicted by the nine
candidates, with one color per value of $w_2$ and one label per value of
$w_1$.

In the region $(-,+)$, $\eta_1$ is off, so $w_1$
has no effect on the preactivation of the target and the nine candidates
collapse into three boundaries, one per value of $w_2$ (the three colors).
When a boundary crosses $z_1=0$ and enters $(+,+)$, where both neurons are on,
it splits again according to $w_1$, which gives the nine boundaries at the
bottom of the figure. Testing the candidates in $(-,+)$ thus determines $w_2$
with $3$ tests instead of $9$, and $w_1$ then costs $3$ more: $3+3$ tests
instead of $3\times3$, which is the gain from $2^{|B| b_w}$ to $|B|\,2^{b_w}$
shown below.

To test $w_2$ this way, the optimizer looks for
a witness for $p=2$. In problem~\eqref{eq:witness-opt}, (i) puts $x$ on the
boundary of the candidate; (ii) switches off every other dead neuron, here
$\eta_1$; (iii) keeps neuron $p$ on, which together confine $x$ to the region
$(-,+)$; and the objective brings the preactivation of $\eta_2$ down towards $0$,
so that $\eta_2$ is barely on and $x$ lies close to $z_2=0$, as the circled
witness. The three boundaries then leave almost the same point and fall in
the same grid step (zoom), so a single measurement credits at most one of the
three values of $w_2$: it tests the three candidates at the same time.

\label{sec:bf-complexity}
When the optimizer succeeds, each dead coordinate is recovered on its own, in
at most $2^{b_w}$ tests, because constraint (ii) switches off the other dead
neurons. The brute force thus takes $|B|\cdot2^{b_w}$ tests instead of
$2^{|B| b_w}$: with 8-bit weights and $|B|=4$, about $2^{10}$ instead of $2^{32}$.
The method applying~\eqref{eq:witness-opt} then reduces the factor $2^{b_w}$
itself: near a witness where neuron $p$ is barely on, one measurement tests all
the candidates whose boundaries share a grid step
(Fig.~\ref{fig:reading-step}).

The brute force and cryptanalysis are complementary: if every coordinate of
the row were unknown, constraint (ii) would require every other neuron of the
layer to be off at once, which is not practically achievable.
Overall, the optimizer moves the cost from queries to computation, a good
trade for the adversary: the brute force cost is linearized (in the number of
unknowns) in oracle queries, and the search for witnesses is paid in offline
computation.

This offline cost is bounded as well. In one attempt on a
neuron, the witness optimizer runs at most $|B| \cdot 2^{b_w}$ times, once
per test.

The cost of one search is harder to bound.
Problem~\eqref{eq:witness-opt} is a constrained optimization. The input space
splits into regions where no neuron of the extracted layers changes state.
Inside a region, every function of the problem is affine. The optimizer then
knows in which direction to move. It does not know whether a witness lies
that way. There are very many regions, and the direction changes from one to
the next, so the problem is nonconvex. Some regions contain no witness at
all, and we know of no method that is guaranteed to find a witness in a
practical time. So we give each search a fixed computation budget, and stop
it when the budget is spent. The offline cost of one attempt is thus at most
the number of searches times this budget.

A search that ends without a witness leaves the dead coordinate unsolved.
This may only mean that the budget ran out, so the coordinate is tried again
later, once the cryptanalysis has provided more information. When no search
finds a witness for a coordinate, we treat it as unreachable, which
Section~\ref{sec:space-removal} handles.

Offline computation is also easier to scale than queries, because the two
are limited by different hardware. Queries must be answered by the target
device, and the adversary cannot make it answer faster. Searches run on the
adversary's own machines. Within a layer, they do not depend on each other,
so they can run in parallel. In our experiments, the queries were the
bottleneck. For this reason, we report the cost of the attack as its online
complexity.

\subsection{Results}
\label{sec:bf-results}
\begin{figure}[!t]
  \centering
  \includegraphics[width=0.65\linewidth]{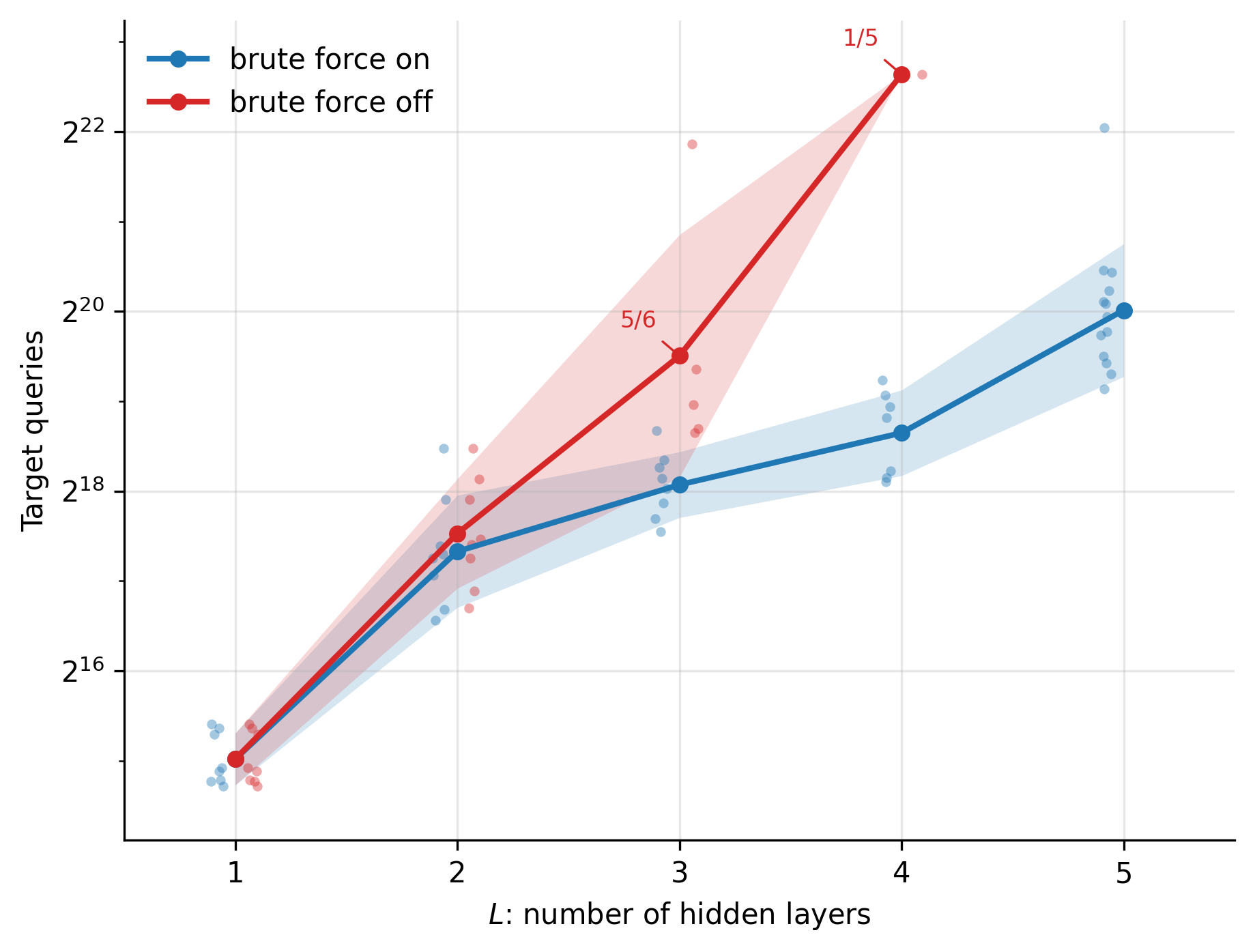}
  \caption{Extraction of \texttt{float32} $64\text{-}16^{L}\text{-}1$ networks with
  8-bit weights against the number of hidden layers $L$ (signature only), with and without the brute force. Mean
  $\pm$ std over seeds; dots are runs, and the labels give the fraction of runs that succeeded.}
  \label{fig:depth-compare}
\end{figure}

Fig.~\ref{fig:depth-compare} compares the attack with and without the brute
force on \texttt{float32} $64\text{-}16^{L}\text{-}1$ networks. In our
experiments, the brute force comes into play from $L=3$, where dead
coordinates appear. From there, the measured query count stays under control
as the depth grows (blue curve), whereas that of the cryptanalysis alone (red
curve) grows sharply, most of its runs timing out beyond $10^7$ queries.

Table~\ref{tab:attack-time} reports our end-to-end extraction experiments.
They include networks on which the cryptanalysis alone failed in our runs.
Examples are $128\to64^{\times2}\to16\to1$, $256\to64\to64\to64\to1$ and
$256\to128\to64\to32\to16\to1$, which we extracted in $2^{21.7}$, $2^{22.9}$ and
$2^{23.7}$ queries, with a measured $\mathtt{FuncEq}$ of $1$, $0.983$ and $1$. In these
three runs, the cost of the brute force was moderate: it accounted for $12.3\%$, $13.9\%$
and $5.5\%$ of the queries, respectively, the rest being the cryptanalysis and sign extraction.

\begin{table}[!b]
\centering
\caption{End-to-end extraction results}
\label{tab:attack-time}
\label{tab:attack-time-sign}
\label{tab:new-networks}
\scriptsize
\setlength{\tabcolsep}{1.3pt}
\resizebox{\linewidth}{!}{%
\begin{tabular}{lllrrrrrrrr}
\toprule
 & & & \multicolumn{4}{c}{\# Queries} & & & & \\
\cmidrule(lr){4-7}
Weights & Precision & Architecture & Cryptanalysis & Brute force & Sign & Total & Attack time & $\mathtt{FuncEq}$ & $\mathtt{LocFuncEq}$ & $\mathtt{LocFuncEq}_{\mathcal{C}}$ ($1-\rho$) \\
\midrule
8-bit & float32 & $128\text{-}64^{\times 2}\text{-}16\text{-}1$
  & $2^{21.5}$ (87.5\%) & $2^{18.7}$ (12.3\%) & $2^{12.8}$ (0.21\%) & $2^{21.7}$ & $\approx 9.2$\,h & $1$ & $1$ & $1$ ($1$) \\
8-bit & float32 & $256\text{-}64^{\times 3}\text{-}1$
  & $2^{22.7}$ (86.0\%) & $2^{20.0}$ (13.9\%) & $2^{12.5}$ (0.07\%) & $2^{22.9}$ & $\approx 21.5$\,h & $0.983$ & $0.977$ & $0.977$ ($1$) \\
8-bit & float32 & $256\text{-}128\text{-}64\text{-}32\text{-}16\text{-}1$
  & $2^{23.6}$ (94.5\%) & $2^{19.5}$ (5.5\%) & $2^{13.0}$ (0.06\%) & $2^{23.7}$ & $\approx 38$\,h & $1$ & $1$ & $1$ ($1$) \\
\midrule
4-bit & int16 & $128\text{-}64^{\times 2}\text{-}16\text{-}1$
  & $2^{23.6}$ (99.0\%) & $0$ (0\%) & $2^{17.0}$ (1.04\%) & $2^{23.6}$ & $\approx 35$\,h & $1$ & $1$ & $1$ ($1$) \\
\bottomrule
\end{tabular}}
\\[4pt]
\parbox{\textwidth}{\footnotesize The attack time is the time that a device
answering $100$ queries per second takes to answer all the queries of the
attack. $\mathtt{FuncEq}$ is computed with
$\mathrm{tol}=10^{-2}$, and $\mathtt{LocFuncEq}$ with $\mathrm{tol}=10^{-2}$,
$\varepsilon=0.1$ and $\gamma=0.99$. The last column gives
$\mathtt{LocFuncEq}$ restricted to the certified region $\mathcal{C}$
(Section~\ref{sec:space-removal}), and, in parentheses, the fraction $1-\rho$ of
the input space that $\mathcal{C}$ covers.}
\end{table}

\section{Trading Coverage for Depth}
\label{sec:space-removal}
The brute force of Section~\ref{sec:bruteforce} pushes back the depth limit of
the attack, but not indefinitely. From six hidden layers on, it fails for some
dead coordinates: the witness optimizer finds no witness for any candidate, and
relaxing its constraints does not help. This section explains why, and shows
how to continue the extraction anyway, at the price of a part of the input
space on which the surrogate is no longer guaranteed.

\label{sec:unreachable}
Some dead coordinates cannot be revived by any choice of probe points. The
boundary of the target neuron may never enter the region of the input space
where the corresponding dead neuron is on. Wherever the attack collects
equations, this neuron outputs zero, and the weight attached to it never appears
in them. Liu et al.~\cite{navigating-deep} call such weights
\emph{unreachable}, and show that no boundary-based attack can recover them.
\begin{definition}[Unreachable weight~{\cite[Section~5.2]{navigating-deep}}]
With the notation of Section~\ref{sec:prelim}, the weight
$A^{(i)}_{k,p}$ of the target neuron $\eta^{(i)}_k$ is
\emph{unreachable} if every critical point of $\eta^{(i)}_k$ lies where the
neuron $\eta^{(i-1)}_p$ of the layer below is off.
\end{definition}
In the terms of Section~\ref{sec:dead}, an unreachable weight is a dead
coordinate that no choice of probe points can revive. The brute force cannot
recover it either: even the true candidate has no witness, since its boundary
never enters the region where $\eta^{(i-1)}_p$ is on.

\label{sec:removal}
When no witness is found for a dead coordinate, the attack knows which
coordinate is missing, so instead of returning a wrong value it gives the
coordinate up: the weight $A^{(i)}_{k,p}$ is set to zero in the
surrogate, and we say that the neuron $\eta^{(i-1)}_p$ is \emph{dropped}. This
is harmless where the neuron is off, since the weight only multiplies its
activation, and wrong where it is on. For the rest of the extraction, the
adversary therefore never queries where a dropped neuron is on, so that no
measurement depends on a missing weight. This is possible because layer $i-1$
is already extracted: the adversary knows where the neuron is on, and it chooses
its queries to avoid it. We call this \emph{space removal}: the attack gives up a part of
the input space in order to continue. The retained region is known and exactly characterized.
\begin{definition}[Certified region]
\label{def:certified}
The \emph{certified region} is the set of inputs where every dropped neuron,
across all layers, is off,
\[
  \mathcal{C} = \bigl\{\,x \in \mathcal{X} : \text{every dropped neuron is off at } x\,\bigr\},
\]
and $\rho = 1-\mu(\mathcal{C})$ is the fraction of the input space that is not certified.
\end{definition}
\begin{wraptable}{r}{0.44\linewidth}
\centering
\footnotesize
\caption{Loss per dropped neuron}
\label{tab:removal-loss}
\begin{tabular}{@{}>{\raggedright\arraybackslash}p{1.3cm}>{\raggedright\arraybackslash}p{2.1cm}>{\raggedright\arraybackslash}p{2.5cm}@{}}
\toprule
Hidden layers $L$ & Mean dropped neurons per run & Median input space lost per dropped neuron \\
\midrule
6 & $2.59$ & $2.66\%$ \\
7 & $5.48$ & $3.46\%$ \\
8 & $6.12$ & $3.57\%$ \\
\bottomrule
\end{tabular}
\end{wraptable}
The surrogate is exact on $\mathcal{C}$, up to estimation errors, since a
missing weight only multiplies the activation of a dropped neuron. The region is
defined by the extracted layers alone: the adversary can test whether an input
lies in $\mathcal{C}$ without querying the oracle, and thus knows where its
surrogate can be trusted. The region is also conservative: outside
$\mathcal{C}$ the surrogate is not guaranteed, but it is not necessarily wrong.

The game of Section~\ref{sec:game} lets the covered fraction
$\beta$ be smaller than $1$, so the loss can be measured for each adversarial
goal (Section~\ref{sec:two-adversaries}). For model stealing, the surrogate
agrees with the target at least on $\mathcal{C}$, so
$\mathtt{FuncEq}_{\mathrm{tol}} \gtrsim 1-\rho$: a small loss is acceptable but a large one defeats the goal.

For evasion, a large loss is not an obstacle, because the adversary chooses
the inputs it attacks and can take them in $\mathcal{C}$. But evasion relies on
the local score, which loses more than $\rho$. An input of $\mathcal{C}$
within $\varepsilon$ of its boundary is not necessarily covered, since its
ball crosses into the region where a dropped neuron is on. Writing
$\rho_\varepsilon$ for the fraction of inputs in this band, the local score
loses it as well,
\[
  \mathtt{LocFuncEq}_{\mathrm{tol},\varepsilon,\gamma}
  \;\gtrsim\; 1-\rho-\rho_\varepsilon.
\]
The band follows the boundaries of the dropped neurons, so $\rho_\varepsilon$
grows with $\varepsilon$ and with their number. The evasion adversary avoids
the band by choosing its clean input $x_0$ at distance more than $\varepsilon$
from the boundary of $\mathcal{C}$: its whole ball then lies where the
surrogate is exact.

How much is lost depends on the target. A weight is unreachable only if the
boundary of the target neuron never enters the region where
$\eta^{(i-1)}_p$ is on, which generally happens when this region is small, so
each dropped neuron is expected to cost little. Table~\ref{tab:removal-loss} measures
it empirically, on runs of \texttt{float32} $64\text{-}16^{L}\text{-}1$
networks: a dropped neuron costs a median of $2.7\%$ to $3.6\%$ of the input
space, depending on $L$. A single dropped neuron is cheap, but the losses accumulate in the deepest networks, where many neurons
are dropped.

\begin{figure}[!t]
  \centering
  \includegraphics[width=0.65\linewidth]{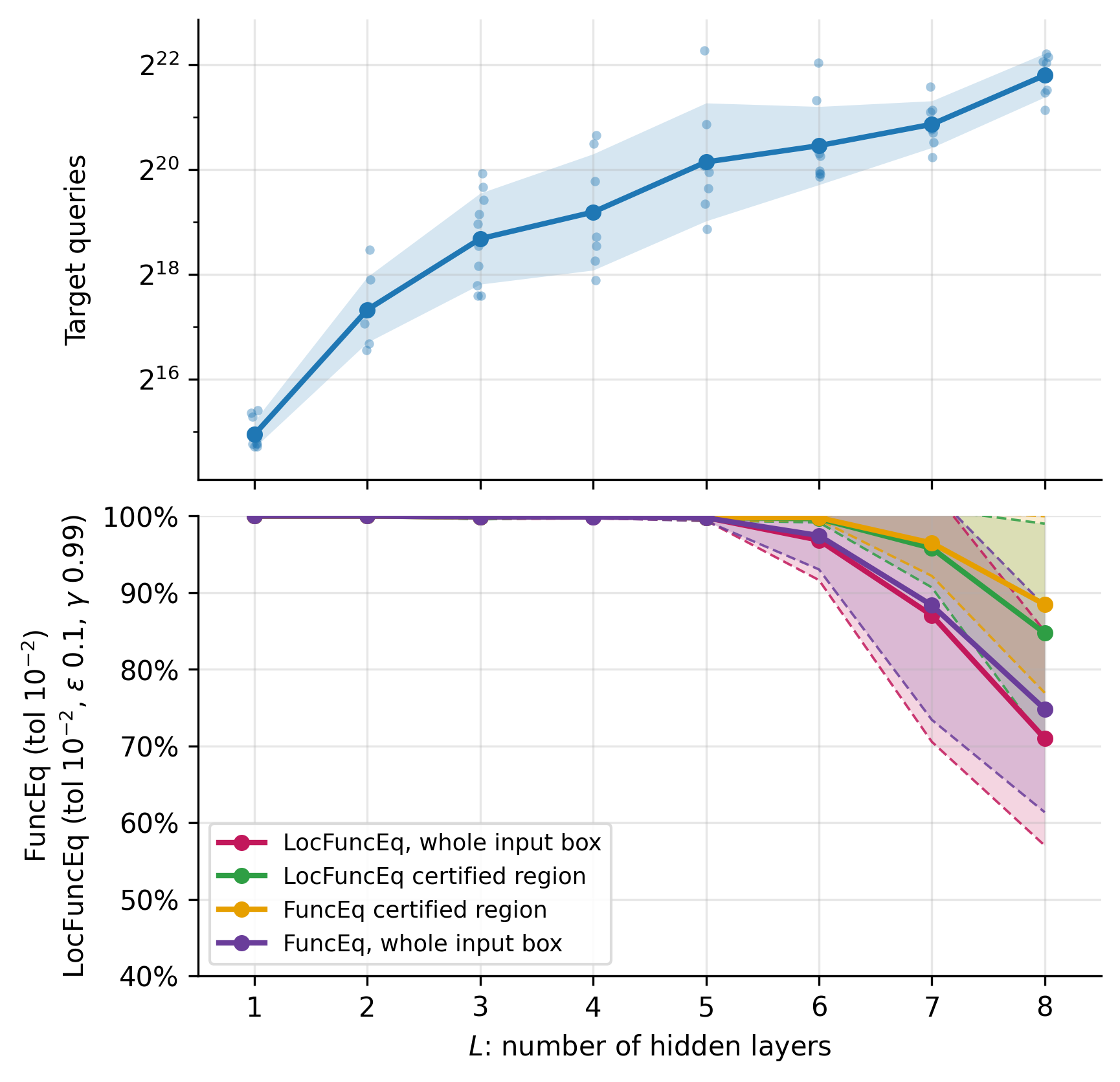}
  \caption{Extraction of \texttt{float32} $64\text{-}16^{L}\text{-}1$ networks with
  8-bit weights against the number of hidden layers $L$ (signature only), with
  brute force and space removal. Top: target queries. Bottom:
  $\mathtt{FuncEq}$ ($\mathrm{tol}=10^{-2}$) and $\mathtt{LocFuncEq}$
  ($\mathrm{tol}=10^{-2}$, $\varepsilon=0.1$, $\gamma=0.99$), on the whole input
  box and restricted to the certified region. Mean $\pm$ std over seeds; dots
  are runs.}
  \label{fig:depth-removal}
\end{figure}

\label{sec:new-networks}
With space removal, the attack goes deeper (Fig.~\ref{fig:depth-removal}). On
\texttt{float32} $64\text{-}16^{L}\text{-}1$ networks, it completes up to
$L=8$ hidden layers, whereas the brute force without removal fails from $L=6$
on and the cryptanalysis alone stops beyond $L=4$
(Fig.~\ref{fig:depth-compare}). The price is the lost coverage, which grows
with $L$: on the whole input box, $\mathtt{FuncEq}$ and $\mathtt{LocFuncEq}$
stay at $100\%$ up to $L=5$, then fall to about $75\%$ and $71\%$ at $L=8$.
Restricted to the certified region, they remain higher, about $89\%$ and
$85\%$ at $L=8$.

On the certified region, the scores should in theory be $100\%$. Three effects
explain why they are not. The local score is below $\mathtt{FuncEq}$ because
of the band along the boundary of $\mathcal{C}$.
$\mathtt{FuncEq}$ itself is below $100\%$ because the errors on the estimated
biases and on the last layer propagate through the layers and exceed
$\mathrm{tol}$ on some inputs.
Finally, neurons that are almost always off are skipped
(Section~\ref{app:out-of-scope}): the adversary cannot tell where they are on,
so this region cannot be excluded from $\mathcal{C}$.
\section{Discussion}
\label{sec:discussion}
The manufacturer of an Edge device can protect its memory, but the device
must still answer queries. Our results show that, for quantized networks
computing in \texttt{float32} or \texttt{int16}, these answers are enough to
recover the model. The networks of Table~\ref{tab:attack-time} are extracted
in $2^{22}$ to $2^{24}$ queries, which a device answering $100$ queries per
second delivers in nine hours to less than two days, and nothing limits the
number of queries of an adversary who holds the device, and who can then copy
the model or prepare evasions against it. Protection therefore cannot rest on
the precision of the arithmetic, and has to act on the queries, for instance by
limiting their number, or by returning labels instead of the soft outputs that
our attack requires. We ran the attack only on networks that we trained
ourselves, never on a deployed product, and we report it so that defenders stop
relying on low precision.

An incomplete extraction is not a failed one. In deep networks, some weights
stay out of reach, and the surrogate is then exact only on a part of the
input space (Section~\ref{sec:space-removal}). For model stealing, this is a
loss. For evasion, it is not: the adversary chooses the inputs that it
attacks, takes them where the surrogate is exact, and the evasion that it
finds there carries over to the target. This matters for the security-critical
uses of these models, such as intrusion detection or biometric authentication.

Quantization plays two opposite roles in these results. On the activations,
it hinders the attack, as expected~\cite{xu2026finiteprecision}: the probing step must fall
in a window that narrows with the precision, and we could not extract
networks with \texttt{int8} activations. On the weights, it helps. Quantized
weights lie on a lattice, and decoding on this lattice removes the
measurement error instead of passing it on to the next layer. The
\texttt{float64} oracle assumed by previous cryptanalytic extractions is
therefore not necessary when the weights are quantized. Whether the
extensions of these attacks to hard labels, other activations and
convolutional networks can be carried to low precision in the same way is
open.

\label{app:beyond-quant}
The brute force of Section~\ref{sec:weightquant} uses weight
quantization only to make the set of candidate values finite, so that they can
be tested one by one. A
real-valued weight could instead be found by refinement: divide its range of
values into small intervals, use measurements to find the interval that
contains the true weight, then divide this interval into smaller ones, and
repeat, the estimate becoming more precise at each round. The limit is the
precision of the oracle: as the intervals shrink, the kinks they predict get
closer and closer, and the oracle must still tell them apart above its
noise. A \texttt{float64} oracle is precise enough to pinpoint the value this
way, so the brute force could then do without weight quantization. A
\texttt{float32} or \texttt{int16} oracle is not: the refinement stops before
reaching the exact weight, and this is where weight quantization helps, since the
search can stop as soon as a single lattice value remains. Lifting this
requirement would drop the assumption that the weights are quantized
(Section~\ref{sec:setting}), and is left as future work.

\label{app:out-of-scope}
Some neurons have almost no boundary inside the query space $\mathcal{X}$: their
pre-activation keeps a constant sign on almost all of $\mathcal{X}$, so no
witness can practically reveal them. On $\mathcal{X}$ such a neuron is either
almost always off, contributing almost nothing, or almost always on, acting
almost as an affine map.
Prior work reports that the out-of-scope neurons met in practice are mostly
always off~\cite{canales2024,carlini2024polynomialtimecryptanalyticextraction}, which is also what
we observe at the depths we attack. Such neurons are simply skipped: we drop them
with their outgoing column, but we cannot certify the region where they are on.
Ito et al.~\cite{ito2026hardlabel} show, however, that almost-always-on
(persistent) neurons do occur, increasingly so with depth. We did encounter such neurons in some
runs, and in this work we chose not to recover them. We believe the
cross-layer extraction of Ito et al.\ carries over to our setting: an always-on
neuron of layer $i-1$ is equivalent to a skip connection from layer $i-2$ to
layer $i$, so it can be recovered from the witnesses of layer $i$ by
adding the outputs of layer $i-2$ to the recovery system, and its weights
then follow from the rank-one structure of the resulting skip blocks. Our brute
force extends in the same way: the coordinates it cannot separate from the skip
block are those of neurons active at every witness, the mirror image of dead
coordinates, and their candidates can be validated where the neuron is off
instead of on. We leave this extension to future work.

Our attack targets small, fully connected ReLU networks with soft outputs. It
assumes that the architecture and the bit-width are known, and relies on a
preliminary experiment on the first layer to choose the probing step. A
stronger adversary could relax these assumptions by measuring the leakage of
the device. Electromagnetic traces already reveal the
architecture~\cite{batina2019csinn}, and Coqueret et al.~\cite{coqueret2024divide} show that
a side channel on the ReLU leaks the sign of each preactivation, which
enables extraction from hard labels, including for CNNs.

Finally, our evidence is experimental. The extraction game
(Game~\ref{alg:extgame}) states what winning means, but we do not
prove how often our adversary wins: a bound on its advantage as a function of
the number of queries, under the rounding-error model, is missing. So is the
converse result, a proof that some mode, such as \texttt{int8} activations,
limits the advantage of every $N$-query adversary. The notions themselves can
be extended too: adding hard-label or leakage oracles to the game would cover
the stronger adversaries above.

\section{Conclusion}
\label{sec:conclusion}
We presented, to our knowledge, the first end-to-end cryptanalytic extraction
of fully connected ReLU networks with quantized weights, under
\texttt{float32} and \texttt{int16} activations. The attack detects the
boundaries of a neuron instead of localizing them, decodes its weights on the
integer lattice that quantization defines, completes the dead coordinates by
an offline search, and, in deep networks, gives up the input regions governed
by unreachable weights. The low precision that Edge devices adopt for
efficiency does not protect their models, and the quantization of the weights
even helps the adversary. Extraction under \texttt{int8} activations remains
open.

\bibliographystyle{IEEEtran}
\bibliography{references}

\section*{Acknowledgments}
We used two generative AI systems, Claude Opus~5.5 and Claude Sonnet~5.5
(Anthropic), in the preparation of this paper.

\emph{Text.} In all sections, we used them to rephrase, restructure and
shorten text that we had drafted, and to propose wording from our
instructions. The technical content, the definitions, the claims and the
results are our own.

\emph{Figs.~\ref{fig:reading-kink}, \ref{fig:reading-step}
and~\ref{fig:layer-boundaries}.} The AI systems generated the code that draws
these figures, from our description. We checked that each one matches the text
it illustrates.

\emph{Code.} The AI systems generated parts of the code base used for the
experiments, under our direction. We designed the attack and the experiments,
and reviewed and tested all the code.

We take full responsibility for the content of the paper.

\clearpage
\begin{appendices}

\section{Why the Live Part Shrinks to the Weight}
\label{app:live}
Section~\ref{sec:split} treats the dead part of $\ker M$ as the only structural
obstacle: the live part is expected to become a line as probe points spread
over the boundary. We justify this in three steps. We first see what a single
probe point determines, then what all probe points determine together, and
finally why this leaves little for live directions but a lot for dead ones.

\subsection{What one probe point determines}
Recall the objects of probe point $j$ from Section~\ref{sec:problem2}.

\begin{definition}[Block of a probe point]
\label{def:block}
Let $\Delta_j\in\mathbb{R}^{d_0\times K_j}$ be the displacements probed at $x_j$,
$P_j\in\mathbb{R}^{d_{i-1}\times d_0}$ the propagation matrix at $x_j$, and
$y_j\in\mathbb{R}^{K_j}$ the signature measured there. We define
\begin{align*}
  Y_j &= \Delta_j^\top P_j^\top \in\mathbb{R}^{K_j\times d_{i-1}},
  & \bar y_j &= y_j/\|y_j\|,\\
  \Pi_j &= \mathrm{Id}_{K_j} - \bar y_j\bar y_j^\top .
\end{align*}
The \emph{block} of probe point $j$ is the matrix $\Pi_jY_j$.
\end{definition}

The matrix $Y_j$ maps a candidate weight vector $w\in\mathbb{R}^{d_{i-1}}$ to the
signature it would produce up to the gain: the true weight satisfies
$y_j = c_jY_j\Ak$. The matrix $\Pi_j$ is the orthogonal projection onto
$\bar y_j^\perp$, so it removes the unknown gain. Hence $\Pi_jY_jw = 0$ if and only if
$Y_jw$ is proportional to $y_j$, that is, if $w$ is consistent with the
measurements at $x_j$ up to a scalar. Since the recovery matrix stacks the
blocks, $\ker M = \bigcap_j\ker(\Pi_jY_j)$.

What does a single block leave undetermined? The answer is the weight itself,
plus the directions that $Y_j$ cannot see.

\begin{lemma}[A block knows the weight, plus what it cannot see]
\label{lem:block}
For every probe point $j$, with exact and nonzero measurements,
\[
  \ker(\Pi_jY_j) \;=\; \spn\big(\Ak\big) \,\oplus\, \ker Y_j .
\]
\end{lemma}

\begin{proof}
By definition, $y_j = c_j Y_j\Ak$ with $c_j\neq 0$, so
$Y_j\Ak = y_j/c_j$. As
$\ker \Pi_j = \spn(y_j)$, we have $\Pi_jY_jw = 0$ if and only if
$Y_jw = \lambda y_j$ for some $\lambda$, that is,
$Y_j\big(w - \lambda c_j\Ak\big) = 0$. This gives both inclusions. The sum
is direct because $Y_j\Ak\neq 0$.
\end{proof}

\subsection{What all probe points determine}
The lemma leaves one question open: which directions does $Y_j$ fail to see?
There are two cases. Either a direction $w$ dies in the network,
$P_j^\top w = 0$, or it survives but is never probed, because the displacements
of $\Delta_j$ miss it. Only the first case is imposed on us: $\Delta_j$ is ours to
choose, and enlarging it costs further queries at a probe point that is
already located. We therefore assume that $\Delta_j$ contains enough displacements,
so that $\ker Y_j = \ker P_j^\top$. Intersecting the blocks then gives
\[
  \ker M \;=\; \bigcap_j \big(\spn(\Ak)\oplus\ker P_j^\top\big).
\]
Every direction of the kernel is thus, at each probe point, a multiple of the
weight plus something that this point cannot see. Beyond the weight, the kernel
contains the directions invisible at every probe point,
$\bigcap_j\ker P_j^\top$,\footnote{It also contains directions that each probe
point sees only as a multiple of the weight, with a factor that differs
between points, as when two groups of probe points see disjoint sets of
coordinates. A probe point seeing both groups removes them.} which includes the
dead part and possibly more.

\subsection{Dead directions stay, live directions disappear}
It remains to compare the two kinds of invisible directions, since both lie in
$\ker P_j^\top$ but depend on very different things.

A coordinate is dead when one neuron of layer $i-1$ is off at every probe
point. This is a single entry of the last activation pattern $I^{(i-1)}(x_j)$, and it can
stay zero along the whole boundary of the target.

A live direction, in contrast, is invisible at $x_j$ only if it is orthogonal
to the image of
\[
  P_j = I^{(i-1)}(x_j)\,A^{(i-1)}\,I^{(i-2)}(x_j)\cdots I^{(1)}(x_j)\,A^{(1)},
\]
which depends on the activation patterns of \emph{all} layers below the target, mixed by the
weight matrices. This image changes every time the boundary of the target
crosses the boundary of a neuron below, which is exactly where a deep boundary
bends, and it does so constantly. A live direction invisible at one probe point
is thus in general seen at another, as $P_j$ is far more diverse than the last
activation pattern.

The live part therefore shrinks to $\spn(\Ak|_F)$ as probe points spread over
the boundary, while the dead part, fixed by the last activation pattern alone, does not.
This is an argument, not a theorem, but it matches what we observe: in our
attack, the live part never had any trouble shrinking to a line.\footnote{A direction invisible at
\emph{every} point of the boundary would be beyond any boundary-based attack,
like an unreachable weight.}

\section{Sign Recovery with a \texttt{float32} Oracle}
\label{app:float32-sign}

Let $x^\circ$ be a critical point of the target neuron $\eta_k^{(i)}$, at a
margin from the boundaries already known, and let $\mathcal{R}$ be the matrix of rows
$\mathcal{R}_{k'} = A_{k'}^{(i)\top} P_{x^\circ}^{(i-1)}$, one per neuron $k'$ of layer $i$.
Along a direction $v$, with $\bar v = v/\norm{v}$, the slopes of the output on
the active and the inactive side of the boundary are, by the chain
rule~\cite[§5.1, App.~A]{zhang2026ppml},
\begin{equation}
  \begin{gathered}
  m^+ = c_k\,\mathcal{R}_k \bar v + \sum_{k' \neq k} c_{k'}I_{k'k'}\,\mathcal{R}_{k'} \bar v,\\
  m^- = \sum_{k' \neq k} c_{k'}I_{k'k'}\,\mathcal{R}_{k'} \bar v,
  \end{gathered}
  \label{eq:sign-slopes}
\end{equation}
where $c_{k'}$ are the downstream gains $c_{k'}^{(i)}$ (Section~\ref{sec:threat-model}),
with the layer index dropped, and
$I_{k'k'} \in \{0,1\}$ the entry of the activation pattern $I^{(i)}(x^\circ)$ of the
other neuron $k'$, the same on both sides. The side with the larger $|m|$ is voted active. The first term of $m^+$
is the signal and the sum is the interference; their ratio
$\mathrm{SIR}(v) = (\mathcal{R}_k v)^2 / \sum_{k' \neq k} (\mathcal{R}_{k'} v)^2$ sets, under a
Gaussian model of the downstream coefficients, the
probability that the vote is correct~\cite[Thm.~9]{zhang2026ppml}, and is
maximized by $v = \mathcal{R}^\dagger \mathbf{1}_k$, with $\mathcal{R}^\dagger$ the pseudo-inverse of
$\mathcal{R}$~\cite[Thm.~7]{zhang2026ppml}. If $x^\circ$ is \emph{pinned}, that is
$\mathcal{R}_k \notin \spn\{\mathcal{R}_{k'}\}_{k' \neq k}$, then this $v$ satisfies $\mathcal{R}_k v = 1$ and
$\mathcal{R}_{k'} v = 0$ for all $k' \neq k$: the interference vanishes, and the vote is
correct. Votes over several critical points are combined by majority, and the
sign is declared once the binomial confidence of the majority exceeds a
threshold~\cite[§6.2]{zhang2026ppml}. This analysis assumes exact slopes, and
does not depend on the length of the step.

The base points $x^\pm$, the queries $x^\omega + \omega\,T\,\bar v$ and the measured
slopes $\hat m^\pm$ are those of Section~\ref{sec:sign-recovery}. The point
$x^\circ$ itself is never queried, and need not be known exactly.

\begin{assumption}[Same regions]
\label{ass:same-regions}
The queries of each side stay in the linear region adjacent to $x^\circ$ on
that side of the boundary.
\end{assumption}

\begin{lemma}[Noisy slopes]
\label{lem:noisy-slopes}
Under Assumption~\ref{ass:same-regions}, on each side $\omega$,
$|\hat m^\omega - m^\omega| \le 2\epsnn/T$, where $m^\omega$ is the noise-free
slope~\eqref{eq:sign-slopes} along $\bar v$, which does not depend on $T$.
\end{lemma}
\begin{proof}
$f_\theta$ is affine on each region, so on each side
$f_\theta(x^\omega + \omega\,T\,\bar v) - f_\theta(x^\omega)$ is exactly $\omega\,T$ times the
slope, which is a constant of the region. The two queries add errors $e(\cdot)$ of at
most $\epsnn$ each, so $\hat m^\omega - m^\omega = \omega\,\bigl(e(x^\omega + \omega\,T\,\bar v) - e(x^\omega)\bigr)/T$, hence $|\hat m^\omega - m^\omega| \le 2\epsnn/T$.
\end{proof}

\begin{proof}[Proof of Proposition~\ref{prop:certified-vote}]
The two linear regions of the proposition are those of
Assumption~\ref{ass:same-regions}. By Lemma~\ref{lem:noisy-slopes} and the
reverse triangle inequality, $\bigl|\,|\hat m^\pm| - |m^\pm|\,\bigr| \le 2\epsnn/T$,
so the measured and the noise-free differences $|\hat m^+| - |\hat m^-|$ and
$|m^+| - |m^-|$ differ by at most $4\epsnn/T$. A measured difference larger
than $4\epsnn/T$ in absolute value therefore has the sign of the noise-free
difference, which is then nonzero.
\end{proof}
At a pinned critical point, with $v = \mathcal{R}^\dagger \mathbf{1}_k$ and $c_k \neq 0$, we have
$\mathcal{R}_k v = 1$ and $\mathcal{R}_{k'} v = 0$ for $k' \neq k$, so $m^- = 0$ and
$|m^+| = |c_k|/\norm{v} > 0$: the noise-free vote, and hence every certified
vote, is the correct sign.
The certificate uses only $\epsnn$, $T$ and the measurements.

The adversary starts from a short length $T$, queries the base points $x^\pm$ and
the points $x^\omega + \omega\,T\,\bar v$, and computes the gap
$G = \bigl|\,|\hat m^+| - |\hat m^-|\,\bigr|$. If $G > 4\epsnn/T$, the vote is
certified and counted. Otherwise, the step is recalibrated from the measured
gap,
\[
  T \leftarrow 1.2\,\frac{4\epsnn}{G},
\]
the length at which the certificate holds for this gap, and the adversary
checks that the new segments still satisfy the same-region condition of
Assumption~\ref{ass:same-regions}, with the certification of
Section~\ref{sec:problem3}. If they do, the points $x^\omega + \omega\,T\,\bar v$ are
queried again and the certificate is tested once more. If the segments leave
their regions, if the certificate fails again, or if $G = 0$, the adversary
moves to another critical point, so a critical point takes at most two rounds.
Choosing the step from earlier measurements does not inflate the error rate,
since Proposition~\ref{prop:certified-vote} holds for every noise realization
and every step.

\section{Details of the Validation}
\label{app:credit}
Section~\ref{sec:validate} accepts a candidate value only after repeated
measurements credit it. This appendix explains why this is safe. We first fix
what a measurement computes. We then compute the probability that a wrong
value is credited (Section~\ref{app:prandom}) and the probability that the true
value is credited (Section~\ref{app:ptrue}), and finally build the sequential
test from the two (Section~\ref{app:test}).

\subsection{What a measurement computes}
\label{app:setup}
A measurement queries $g_0,\dots,g_3$, equally spaced on a diagonal, and gets
$\hat f_r=f_r+e_r$, where $f_r=f_\theta(g_r)$ and $e_r$ is the noise of query $r$. With
the rises $\delta_r=\hat f_{r+1}-\hat f_r$, it computes
\[
  \hat u = \frac{\delta_1-\delta_2}{\delta_0-\delta_2}
          = \frac{\mathrm{num}}{\mathrm{den}},
\]
and credits a candidate $w$ when $|\hat u-u_w|\le\mathrm{tol}_u$
(Fig.~\ref{fig:reading-step}). In terms of the queries,
\[
\begin{aligned}
  \mathrm{den} &= (f_1-f_0)-(f_3-f_2) + \underbrace{(-e_0+e_1+e_2-e_3)}_{E_{\mathrm{den}}},\\
  \mathrm{num} &= (-f_1+2f_2-f_3) + \underbrace{(-e_1+2e_2-e_3)}_{E_{\mathrm{num}}}.
\end{aligned}
\]
We model the noise as Gaussian, $e_r\sim\mathcal N(0,\zeta^2)$ i.i.d. The error
is a deterministic function of the input, but the fresh diagonals are random,
and the four queries are far apart compared with the rounding, so we treat
their errors as independent. Each error is also a sum of many roundings
through the layers; when these roundings are independent with mean zero, the
central limit theorem makes such a sum close to
Gaussian~\cite[Sec.~1]{higham2019probabilistic}. The test of Section~\ref{app:test} then takes $\mathrm{proba}_{\mathrm{true}}$ from
the noise bound $\epsnn$ alone, and $\mathrm{proba}_{\mathrm{rand}}$ from the law of
Section~\ref{app:prandom}.

\subsection{A wrong value: the position is Cauchy}
\label{app:prandom}
If $w$ is wrong, the target is affine on the four points, where $w$ expects
a kink. We show that the measured position is then Cauchy distributed, so
that the chance of landing near the prediction depends on $\mathrm{tol}_u$
alone.

\begin{lemma}[Credit probability of a wrong value]
\label{lem:prandom}
If $f_\theta$ is affine on $g_0,\dots,g_3$, then $\hat u$ follows a
$\mathrm{Cauchy}(\tfrac12,\tfrac{\sqrt5}{2})$ distribution, whatever
$\zeta$. Its probability of falling within $\mathrm{tol}_u$ of a prediction
$u_w$ is
\[
  \begin{aligned}
  \mathrm{proba}_{\mathrm{rand}}
  &= \frac1\pi\Bigl[\arctan\frac{2\,(u_w+\mathrm{tol}_u-\frac12)}{\sqrt5}\\
  &\qquad\quad - \arctan\frac{2\,(u_w-\mathrm{tol}_u-\frac12)}{\sqrt5}\Bigr]\\
  &\le \frac{4\,\mathrm{tol}_u}{\pi\sqrt5} \approx 0.57\,\mathrm{tol}_u.
  \end{aligned}
\]
\end{lemma}

\begin{proof}
An affine $f_\theta$ has equal rises on
equally spaced points, so the signal parts of $\mathrm{den}$ and $\mathrm{num}$
vanish: $\mathrm{den}=E_{\mathrm{den}}$ and $\mathrm{num}=E_{\mathrm{num}}$,
and $\hat u$ is a ratio of two noise terms.

$E_{\mathrm{num}}$ and $E_{\mathrm{den}}$ are
correlated, so split $E_{\mathrm{num}}=\tfrac12E_{\mathrm{den}}+E_\perp$ with
\[
  E_\perp = \tfrac12e_0-\tfrac32e_1+\tfrac32e_2-\tfrac12e_3 .
\]
The coefficients of $E_\perp$ and of $E_{\mathrm{den}}$ are orthogonal,
$\tfrac12(-1)-\tfrac32(1)+\tfrac32(1)-\tfrac12(-1)=0$, so the Gaussians
$E_\perp$ and $E_{\mathrm{den}}$ are independent. Their standard deviations are
$\zeta\sqrt{\tfrac14+\tfrac94+\tfrac94+\tfrac14}=\sqrt5\,\zeta$ and
$\zeta\sqrt{1+1+1+1}=2\zeta$.

Hence
\[
  \hat u = \frac12 + \frac{E_\perp}{E_{\mathrm{den}}}
         = \frac12 + \frac{\sqrt5\,\zeta\,Z_1}{2\zeta\,Z_2}
         = \frac12 + \frac{\sqrt5}{2}\,\frac{Z_1}{Z_2},
\]
with $Z_1,Z_2$ independent standard normals. The ratio of two independent
standard normals is a standard Cauchy variable, so $\hat u$ is
$\mathrm{Cauchy}(\tfrac12,\tfrac{\sqrt5}{2})$. The noise level $\zeta$ cancels: louder noise
does not move $\hat u$ closer to the prediction.

The $\mathrm{Cauchy}(\tfrac12,\tfrac{\sqrt5}{2})$
distribution function is $\tfrac12+\tfrac1\pi\arctan\bigl(2(x-\tfrac12)/\sqrt5\bigr)$,
which gives the exact expression. Its density is at most $2/(\pi\sqrt5)$,
and the window $[u_w-\mathrm{tol}_u,u_w+\mathrm{tol}_u]$ has length
$2\,\mathrm{tol}_u$, which gives the bound.
\end{proof}

The Cauchy distribution is spread over the whole step and beyond, so a
narrow window rarely catches it: $\mathrm{proba}_{\mathrm{rand}}$ is set by the size of
the window, and halving $\mathrm{tol}_u$ halves it.

\subsection{A true value: the credit probability grows with the signal}
\label{app:ptrue}
If $w$ is the true value, the target has a kink at the predicted position $u$
in the middle step. Let $\Lambda$ be the bend of the kink, that is, the change
of the rise across it; for a step $h$ along the diagonal, of unit direction $v$, $\Lambda=\kappa(v)\,h$,
with $\kappa(v)$ the unit response of Section~\ref{sec:noise}, and $a=|\Lambda|/\zeta$ the bend in units of the noise standard deviation. The larger $a$ is, the closer $\hat u$ gets to $u$.

\begin{lemma}[Credit probability of the true value]
\label{lem:ptrue}
For large $a$, $\hat u-u$ is approximately Gaussian with standard deviation
$\sqrt{V(u)}/a$, where $V(u)=6-4u(1-u)\in[5,6]$. The true value is thus
credited with probability
\[
  \mathrm{proba}_{\mathrm{true}} \;\approx\; 2\,\Phi\!\left(\frac{a\,\mathrm{tol}_u}{\sqrt{V(u)}}\right)-1,
\]
which increases with $a$ and tends to $1$.
\end{lemma}

\begin{proof}
\emph{Without noise,} the first and last steps lie on either side of the kink,
so $\delta_0$ and $\delta_2$ are the rises on the two sides, with
$\Lambda=\delta_0-\delta_2$. The middle step is covered by the left rise over a fraction
$u$ and by the right one over $1-u$, so $\delta_1=u\,\delta_0+(1-u)\,\delta_2$. Hence
$\mathrm{den}=\Lambda$, $\mathrm{num}=u\Lambda$, and $\hat u=u$.

\emph{With noise,} $\mathrm{den}=\Lambda+E_{\mathrm{den}}$ and $\mathrm{num}=u\Lambda+E_{\mathrm{num}}$, so
\[
  \begin{split}
  \hat u-u &= \frac{\mathrm{num}-u\,\mathrm{den}}{\mathrm{den}}
  = \frac{E_{\mathrm{num}}-u\,E_{\mathrm{den}}}{\Lambda+E_{\mathrm{den}}} \\
  &\approx \frac{E_{\mathrm{num}}-u\,E_{\mathrm{den}}}{\Lambda}
  \end{split}
\]
when $|\Lambda|\gg\zeta$. The numerator is
$u\,e_0-(1+u)\,e_1+(2-u)\,e_2-(1-u)\,e_3$, a Gaussian of variance
$\zeta^2\bigl(u^2+(1+u)^2+(2-u)^2+(1-u)^2\bigr)=\zeta^2V(u)$. Dividing by
$\Lambda$ gives a standard deviation $\zeta\sqrt{V(u)}/|\Lambda|=\sqrt{V(u)}/a$.
The true value is credited when $|\hat u-u|\le\mathrm{tol}_u$, which has the
stated probability.
\end{proof}

In short, the stronger the signal, the more often the true value is credited,
whereas the chance of crediting a wrong value does not depend on the signal.

To see how strong the signal must be, take $\mathrm{proba}_{\mathrm{true}}\ge0.95$. Since
$\Phi(1.96)=0.975$, the formula of Lemma~\ref{lem:ptrue} gives
$\mathrm{proba}_{\mathrm{true}}\ge0.95$ as soon as $a\,\mathrm{tol}_u/\sqrt{V(u)}\ge1.96$. As
$V(u)\le6$, it is enough that
\[
  a\,\mathrm{tol}_u \;\ge\; 1.96\sqrt6 \;\approx\; 4.8 .
\]
With $\mathrm{tol}_u=1/49$ this means $a\ge235.2$, that is, a bend
$|\Lambda|\ge236\,\zeta$. The requirement $|\Lambda|\ge200\epsnn$ of
Section~\ref{app:test} (an SNR of 50) implies it: since each query exceeds
$\epsnn$ with probability at most $1/100$, the Gaussian model gives
$\epsnn\ge2.58\,\zeta$, hence $|\Lambda|\ge515\,\zeta$. A smaller $\mathrm{tol}_u$ lowers $\mathrm{proba}_{\mathrm{rand}}$,
but it needs a stronger signal to credit the true value as often.

\subsection{The sequential test}
\label{app:test}
The two probabilities are all the test needs. We first choose where to measure,
then the tolerance, which fixes both probabilities, and finally the test.

\subsubsection{Where to measure}
The bend $\Lambda$ seen at the output is the kink of the target neuron carried
through the network, scaled by its downstream gain
(Section~\ref{sec:threat-model}). This gain depends on which neurons are
active, hence on where in the input space the measurement is taken: the same
candidate may show a strong signal at one place and almost none at another,
where $\mathrm{proba}_{\mathrm{true}}$ falls towards $\mathrm{proba}_{\mathrm{rand}}$. A weak signal,
however, only makes the true value harder to accept; it never helps a wrong
one, whose $\mathrm{proba}_{\mathrm{rand}}$ does not depend on the signal
(Section~\ref{app:prandom}). Since what matters is to avoid false positives,
we can afford to be demanding on the place: we require the bend to be at least
fifty times the worst noise of a measurement, $|\Lambda|\ge200\epsnn$, and when it
is not, we move elsewhere and repeat until it is, at the cost of more queries.

\subsubsection{Tolerance and credit probabilities}
This requirement fixes the tolerance. When no query exceeds the noise bound
$\epsnn$, $|E_{\mathrm{den}}|\le4\epsnn$, so $|\mathrm{den}|\ge|\Lambda|-4\epsnn\ge196\epsnn$, and,
since the coefficients of $E_{\mathrm{num}}-u\,E_{\mathrm{den}}$ sum in absolute value to $4$,
\[
  |\hat u-u| \;\le\; \frac{4\epsnn}{196\epsnn} \;=\; \frac{1}{49} .
\]
A tolerance $\mathrm{tol}_u=1/49$ therefore credits the true value whenever no
query exceeds $\epsnn$. Each query exceeds $\epsnn$ with probability at most
$1/100$ by definition of $\epsnn$ (Section~\ref{sec:precision}), so by a union
bound none of the four does with probability at least $0.96$, and
$\mathrm{proba}_{\mathrm{true}}\ge0.96$. For a wrong value, Section~\ref{app:prandom} gives
$\mathrm{proba}_{\mathrm{rand}}\le4\,\mathrm{tol}_u/(\pi\sqrt5)=4/(49\pi\sqrt5)\approx0.012$,
whatever the noise level.

\subsubsection{The test}
Measurements are taken on fresh diagonals and combined with Wald's sequential
probability ratio test~\cite{wald1945}: each credit adds
$\ln(\mathrm{proba}_{\mathrm{true}}/\mathrm{proba}_{\mathrm{rand}})$ to a score and each miss subtracts
$\ln\bigl((1-\mathrm{proba}_{\mathrm{rand}})/(1-\mathrm{proba}_{\mathrm{true}})\bigr)$; the candidate is
accepted when the score reaches $\ln(1/\alpha)$ and rejected when it falls to
$\ln\alpha'$. For a wrong value, each measurement credits with probability at most
$\mathrm{proba}_{\mathrm{rand}}$, and more credits only raise the score, so by Wald's
bound~\cite{wald1945} the score ever reaches $\ln(1/\alpha)$ with probability at
most $\alpha$, whatever the actual signal. We
take $\alpha=10^{-9}$, which keeps the risk of any wrong weight below
$10^{-3}$ over $10^{6}$ validations, and $\alpha'=10^{-2}$. With
$\mathrm{proba}_{\mathrm{true}}=0.96$ and $\mathrm{proba}_{\mathrm{rand}}=0.012$, a credit adds $4.41$
and a miss subtracts $3.21$, so a candidate is accepted after
$\lceil\ln(10^{9})/4.41\rceil=5$ credits without a miss, and rejected after
$\lceil\ln(10^{2})/3.21\rceil=2$ misses without a credit.

\section{Results of the Noise Estimation}
\label{app:noise-estimation}
\begin{figure}[!t]
  \centering
  \includegraphics[width=0.6\linewidth]{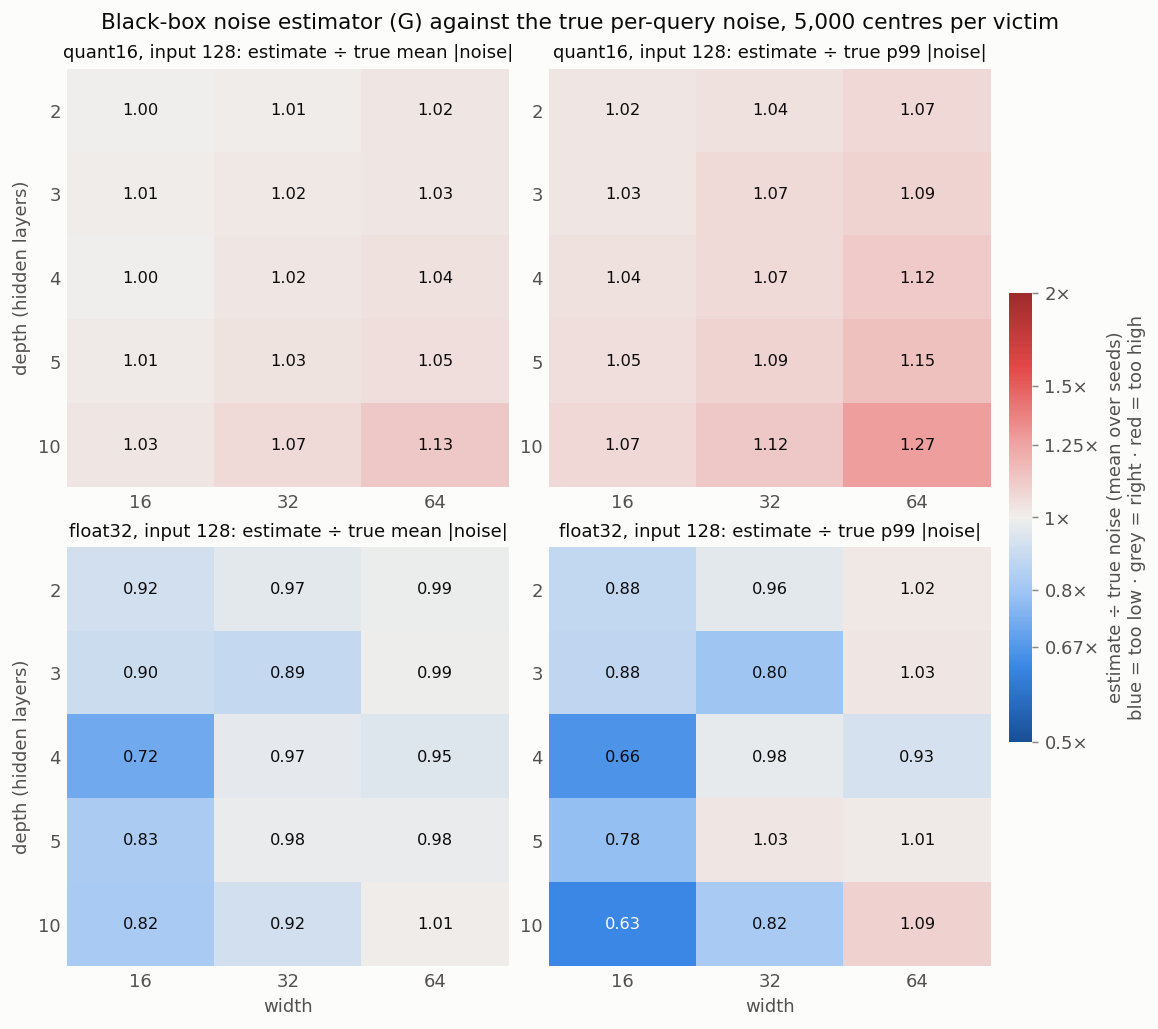}
  \caption{Accuracy of the black-box noise estimation: estimate divided by the true
  noise, for the mean (left) and the 99th percentile (right) of $|e(x)|$,
  against the width and the number of hidden layers. Each cell is a mean over
  three seeds; gray is a correct estimate, blue too low and red too high.}
  \label{fig:noise-estimation}
\end{figure}

The estimator samples $5000$ random points of the input space, and queries the
oracle at each of them and at five symmetric pairs of points around it, along
a random direction: $55\,000$ queries in total. The half-lengths of these
segments range from $2^{-16}$ to $2^{-12}$ of the width of the query box, so
that few segments contain a kink while the queries round independently. A
second difference far above the others reveals a kink, and only the part of
the segment free of kinks is kept. A straight line fitted to the remaining
outputs leaves residuals that are samples of the noise, from which we take the
mean and the 99th percentile of the magnitude.

Fig.~\ref{fig:noise-estimation} is generated as follows. The architectures
have input dimension $128$ and widths $16$, $32$ and $64$, with $2$, $3$, $4$,
$5$, $10$ or $15$ hidden layers, in both settings: $36$ architectures. For
each, we train $3$ networks from different seeds, which gives $108$ networks.
They are trained like the targets of the attack but with a lighter budget
($10\,000$ samples, $50$ epochs). On each network, the estimator is run
as above, with queries on inputs that \texttt{float32} represents exactly. The
true noise is measured on the same queries, as the difference between the
oracle and the \texttt{float64} evaluation of the network on the same input;
we take its mean and its 99th percentile in magnitude. For each network, the
ratio of the estimate to the true value is computed for the two statistics, and
each cell of the figure is the mean of this ratio over the $3$ seeds of an
architecture.

\end{appendices}
\end{document}